# Two-Dimensional versus Three-Dimensional U-Net for Ischemic Stroke Lesion Segmentation: Effects of Diffusion Input and Lesion Size

Aderoju Abiola Mayokun[1*], Ekundayo Hunsipe[1], Ajose Tomilola[1], Odim Mba[1]

[1] Department of Computer Science and Mathematics, Mountain Top University, Ibafo, Ogun State, Nigeria

***Corresponding author:** Aderoju Abiola Mayokun, amaderoju@mtu.edu.ng. https://orcid.org/0009-0007-5867-1404

*Preprint. This manuscript has been submitted to the International Journal of Imaging Systems and Technology and has not yet been peer reviewed.*

**Acknowledgements.** We thank the ISLES’22 organisers for making the dataset publicly available.

# Abstract

**Background.** Automated segmentation of acute-to-subacute ischemic stroke lesions on diffusion-weighted imaging (DWI) is less reliable for small lesions, and published pipelines rarely isolate single design choices.

**Methods.** We used the 250 training cases of the Ischemic Stroke Lesion Segmentation 2022 (ISLES’22) challenge. Preprocessing registered fluid-attenuated inversion recovery (FLAIR) images to DWI, harmonised apparent diffusion coefficient (ADC) units and derived exponential ADC and an estimated b0 image without losing lesion voxels. Fifty cases formed a locked test set, and 200 were split into five folds stratified by lesion burden. A three-dimensional (3D) and a two-dimensional (2D) U-Net (DynUNet) were trained identically on four input representations (40 runs) and compared with paired Wilcoxon tests and Holm correction.

**Results.** The 3D network outperformed the 2D network at every input: on development cases by a median of 0.025–0.037 in Dice and 0.100–0.144 in lesion-wise F1 (Holm $p < 0.001$). On the test set, the 3D setups reached a Dice of 0.782–0.790 and a lesion-wise F1 of 0.702–0.718, against 0.731–0.765 and 0.608–0.663 for 2D. No input improved on DWI and ADC alone in the 3D network (Holm $p \geq 0.16$). The gap was largest for lesions under 1 mL, persisted when the 2D training budget was doubled, and held for lesion-wise F1 in bidirectional transfer between two source subsets.

**Conclusions.** Network dimensionality mattered more than diffusion input, especially for small lesions. Adding FLAIR, exponential ADC or an estimated b0 image to DWI and ADC gave no significant benefit to a 3D U-Net.

**Keywords:** ischemic stroke; lesion segmentation; diffusion-weighted imaging; deep learning; U-Net; ISLES’22

**Key points**

- A 3D DynUNet detected stroke lesions more reliably than a 2D DynUNet at every input.
- Adding FLAIR, exponential ADC or an estimated b0 image did not significantly improve the 3D network.
- Lesion-wise F1 and lesion-size reporting showed network differences that Dice alone understated.

# 1. Introduction

Diffusion-weighted imaging (DWI) is highly sensitive to acute ischemic injury and is widely used as the reference for the ischemic core [1]. The volume and location of the diffusion lesion inform reperfusion decisions, help identify the cause of the stroke and relate to outcome. Manual delineation is slow and reader-dependent, which limits its use in routine care and in large research cohorts [2, 3]. Automated segmentation addresses both problems, and the Ischemic Stroke Lesion Segmentation (ISLES) challenges have made methods comparable on shared data and metrics [3, 4].

Deep learning is now the dominant approach. The 2022 edition, ISLES’22, focused on acute-to-subacute infarcts in routine clinical DWI, apparent diffusion coefficient (ADC) maps and fluid-attenuated inversion recovery (FLAIR) images from three centres. All valid final submissions used deep learning, most of them nnU-Net or other U-Net variants [1]. The winning method reached a Dice score of 0.79 and a lesion-wise F1 of 0.82 on the hidden test set [5], and an ensemble of leading methods, DeepISLES, was later validated on a large external clinical cohort [1].

These results come from complete pipelines that differ in many choices at once, including network dimensionality, input sequences, preprocessing, loss, training length and ensembling. A challenge ranking therefore shows which pipeline performed best, but not which choice made the difference. Recent systematic reviews also report that most published stroke segmentation models use 2D inputs and that few studies validate their models externally or analyse performance by lesion size [6, 7]. Three choices are particularly relevant for clinical stroke MRI. First, clinical DWI is acquired with thick slices (2 to 6.5 mm in ISLES’22), so it is not clear whether a 3D network gains from through-slice context or whether a 2D network that reads one slice at a time is sufficient. Second, teams differed in whether they used FLAIR, which is stored in its own space and must be registered to the diffusion data, and the diffusion signal itself can be presented to a network in several physically motivated forms. Third, infarcts range from sub-millilitre embolic lesions to large territorial strokes. Dice is dominated by large lesions, so averaged scores can hide poor performance on small lesions, which are the hardest to see and remain clinically relevant.

### 1.1 Diffusion MRI in acute ischemic stroke

In acute ischemia, cytotoxic oedema restricts water diffusion, so the infarct appears bright on DWI and dark on the ADC map. In the multicentre PRE-FLAIR study of 543 patients scanned within 12 hours of onset, DWI showed the acute lesion in 95% of patients and FLAIR in 50% [8]. DWI signal also carries T2 weighting. This T2 shine-through increases over the days after onset, and in a prospective series of 92 patients infarct signal on DWI did not return to normal until about 57 days [9]. Two derived images separate the diffusion effect from the T2 effect. The exponential ADC image, the ratio of diffusion-weighted to b0 signal, removes the T2 component while keeping the lesion bright [10]. The b0 image, which can be recovered from DWI and ADC under a mono-exponential decay model, provides T2-weighted contrast already aligned with the diffusion data.

ADC values are also used directly to estimate the core. A threshold of $620 \times 10^{-6}$ $mm^2/s$, derived from 14 patients of the DEFUSE study, identified tissue destined to infarct with 69% sensitivity and 78% specificity [11] and is used in the RAPID software. In a later cohort of 108 patients, automated delineation with this threshold reached a median Dice of 0.43 against manual lesions, and the authors judged it unreliable for very small lesions because ADC maps are noisy [12]. FLAIR adds information of a different kind: acute lesions become visible on FLAIR over hours, and a DWI-FLAIR mismatch identified patients within 4.5 hours of onset with 78% specificity and 62% sensitivity [8].

### 1.2 Stroke lesion segmentation benchmarks

ISLES 2015 provided the first public multi-centre benchmark for stroke lesion segmentation from multispectral MRI. Across 16 participating groups, acute perfusion lesion estimation proved feasible while sub-acute lesion segmentation remained inaccurate, and no single algorithmic feature distinguished the best methods [3]. ISLES’22 moved the focus to acute and subacute infarcts in unprocessed clinical data, with 400 cases from three centres, of which 250 were released for training [4]. Of 15 submissions to the final test phase, 12 met the challenge requirements. All used deep learning; nnU-Net and U-Net-like networks were most common, a combination of Dice and cross-entropy was the most frequent loss, and most teams used all three sequences [1]. The winning team led on detection metrics, while the NVAUTO team led on Dice and volume difference. DeepISLES, an ensemble of the leading submissions, reached a median Dice of 0.82 and a median lesion-wise F1 of 0.86 on its internal test set [1].

Two recent systematic reviews summarise the wider literature. Baaklini and Valdés Hernández [6] retained 41 deep learning studies of acute and subacute lesion segmentation on MRI published between 2015 and 2023. Of these, 27 used 2D and 12 used 3D inputs, the generalisability of most algorithms was rated low, and only six studies analysed performance by lesion size, four of which found lower accuracy for small lesions. Salehi et al. [7] pooled 101 machine learning studies of acute ischemic stroke segmentation on CT or MRI. Most models used 2D inputs (68.6%), no architecture was categorically superior across metrics, and the authors called for harmonised reporting and external validation.

### 1.3 Two-dimensional and three-dimensional networks

U-Net [13] and its volumetric extension [14] underlie most current methods. nnU-Net configures 2D and 3D U-Nets from the properties of each dataset and showed that careful configuration often matters more than architectural novelty [15]. Its authors also noted that 3D methods can lose their advantage on strongly anisotropic data, where a 2D network may be the more robust choice [16]. In acute stroke, Zhang et al. [17] segmented DWI lesions with a 3D fully convolutional DenseNet, and Liu et al. [2] trained network ensembles on 2,348 clinical DWI scans and reported better detection of small lesions and fewer false positives than the 3D patch-based DeepMedic. Kim et al. [18] reported that a 3D U-Net for DWI infarct segmentation reached high sensitivity in routine clinical data but produced false positives from infarct mimics. Comparisons between 2D and 3D networks often change dimensionality together with other settings, such as network family, patch size or training budget. A recent large benchmark found that many claimed gains over well-configured U-Net baselines did not hold once such confounders were controlled, and recommended that validation separate the factor under study from confounding performance boosters [19].

### 1.4 Input representation

Input choices in ISLES’22 varied. Most teams used DWI, ADC and FLAIR together [1]. The NVAUTO team used only DWI and ADC, because FLAIR has a higher resolution and is slightly misaligned with the label space [20]. The winning team combined two models based on DWI and ADC: one trained jointly on both sequences and applied to DWI, and one that took both sequences as input channels [5]. Because each input choice came together with a different architecture, loss and ensemble, the challenge results do not show whether FLAIR helps once registration is handled, or whether derived diffusion images add information that a network does not already extract from DWI and ADC.

### 1.5 Lesion burden, evaluation metrics and generalisation

Dice is computed over voxels, so a large lesion dominates the score and a missed small lesion barely changes it. The Metrics Reloaded framework lists neglect of small structures as a common pitfall of Dice-based validation and argues that metrics should be chosen with the size and number of target structures in mind [21]. ISLES’22 therefore ranks methods on lesion-wise F1 and lesion count difference as well as on Dice and volume difference [1]. Reinke et al. [22] catalogue such metric-related pitfalls in detail, and Ostmeier et al. [23] proposed evaluation metrics for neuroimaging references that are uncertain, small or empty, a situation that arises in stroke datasets with sub-millilitre and lesion-free cases. On the training side, blob loss adds an instance-level term to Dice-based losses to favour the detection of small instances, and improved lesion-wise F1 for multiple sclerosis lesions by about 5% compared with soft Dice loss [24]. The dataset was assembled to cover a wide range of lesion size, count and location, including small embolic and cortical infarcts [4], yet results are commonly reported as averages over all cases.

Models trained on public data can also lose accuracy on data from other hospitals. The ISLES’22 winning method reached a Dice of 0.79 on the challenge test set, against 0.60 and 0.74 on two datasets from an external hospital [5]. The DeepISLES analysis compared centres seen in training with an unseen centre and validated the ensemble on an external clinical cohort of 1,686 patients [1].

### 1.6 Aims of this study

This study keeps preprocessing, data splits, training schedule and evaluation fixed, and provides a controlled comparison of 2D and 3D DynUNet implementations and four input representations under this shared framework. The two implementations necessarily differ in patch shape, batch size and depth (Section 2.4), so the comparison concerns these two implementations rather than dimensionality as a fully isolated variable. Every development case receives one out-of-fold prediction from every setup, so all comparisons are paired by case. Lesion-wise F1 is reported alongside Dice, results are broken down by lesion burden, and a locked internal test set and a bidirectional source-transfer evaluation complement the cross-validation. This design follows the recommendation that validation should separate the factor under study from confounding performance boosters [19]. The study runs on free cloud GPUs, which shows what a controlled comparison can achieve with modest computing resources.

Specifically, it examines the three choices outlined above on the 250 public ISLES’22 training cases. It addresses three questions:

1. Does a 3D U-Net outperform a 2D U-Net from the same family under the same training budget, data and evaluation?
2. Does the input representation of the diffusion data (DWI and ADC alone, with registered FLAIR, with exponential ADC, or with an estimated b0 image) change segmentation performance?
3. How does performance change with lesion burden, and do the answers to the first two questions depend on lesion size?

Two follow-up experiments examine whether the answer to the first question holds when the 2D network trains for twice as long, and when models are tested on a source subset they were not trained on.

# 2. Materials and methods

Fig. 1 summarises the study design.

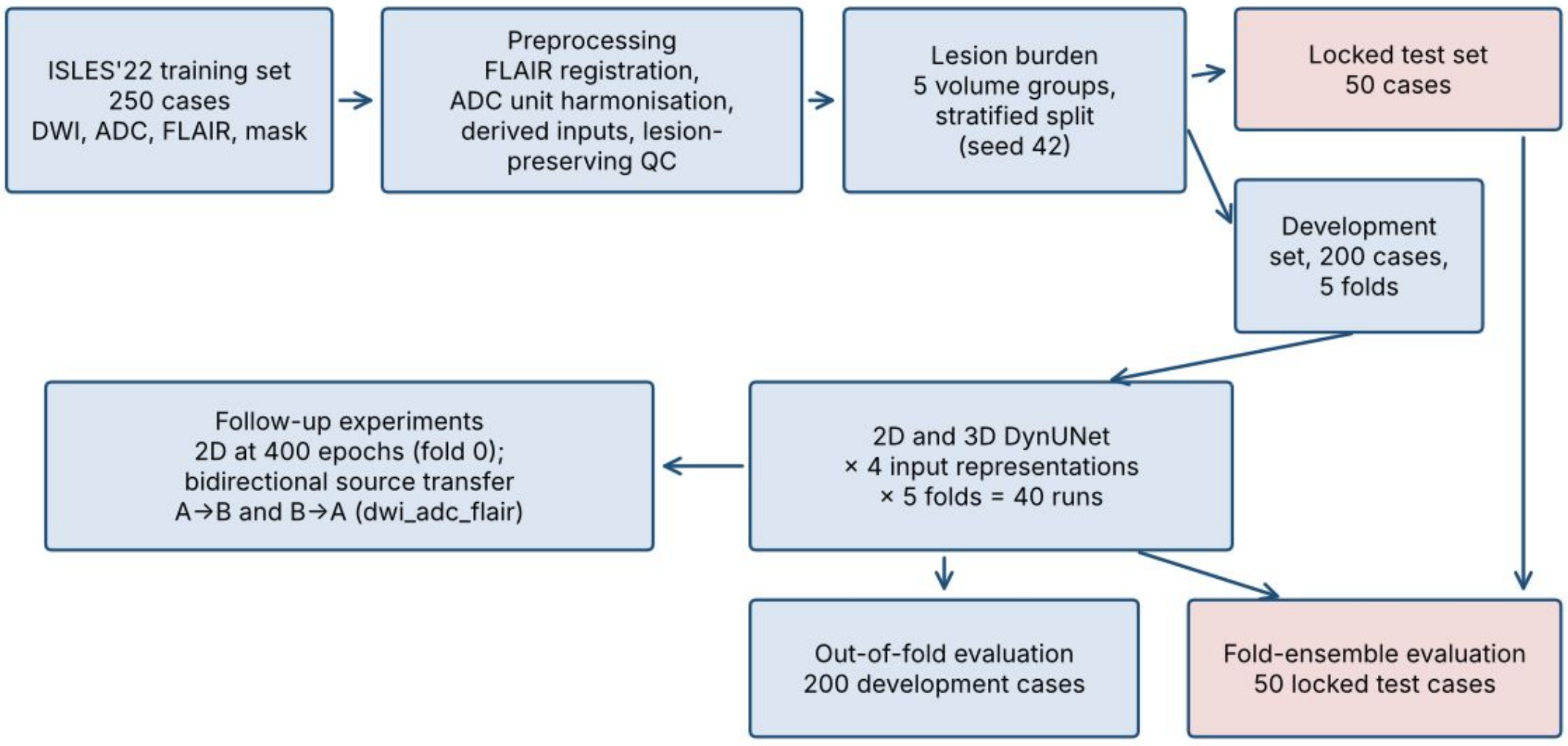

**Fig. 1** Study design. All setups share the same preprocessing, data splits, training schedule and evaluation. The locked test set was used once, after all model choices were fixed.

## 2.1 Dataset

We used the 250 expert-annotated training cases of the ISLES’22 challenge [4]. The full collection holds 400 cases; the remaining 150 form a hidden test set kept by the organisers. Each case contains a DWI trace image at $b = 1000$ $s/mm^2$, an ADC map from the same acquisition, a FLAIR image acquired at a different resolution in its own native space, and a binary infarct mask defined in the DWI and ADC space. The data come from three stroke centres and were acquired in routine clinical imaging on 3T Philips (Achieva, Ingenia), 3T Siemens (Verio) and 1.5T Siemens MAGNETOM (Avanto, Aera) scanners. The organisers released all images in native space, skull-stripped and in NIfTI format following the BIDS convention.

The training set was accessed through a public Kaggle copy (orvile/isles-2022-brain-stoke-dataset) whose description matches the official Zenodo release: 250 cases, three sequences, native space and skull-stripped images. In this copy, the DWI and ADC files keep their pre-release source names, which follow five naming styles in two families (Supporting Information, Table S1). Files were therefore matched by the sequence role encoded in the ISLES folder name and by the case number in the folder path, with empty entries skipped and all four files of a case taken from the same location. This produced 250 complete cases with no duplicates.

## 2.2 Preprocessing

All steps were carried out on the DWI grid, and the lesion mask was never interpolated. The pipeline was implemented in Python with SimpleITK, NumPy, SciPy and scikit-learn.

**Reference grid.** DWI defined the reference grid. When an ADC or mask image matched DWI in size but differed slightly in header geometry, the DWI header was copied without resampling. Masks were binarised (any value above 0) and stored as 8-bit integers.

**FLAIR registration.** FLAIR was registered to DWI with a rigid (6 degrees of freedom) Euler transform, using Mattes mutual information (50 histogram bins, 25% random sampling, metric restricted to DWI voxels above 0), a regular step gradient descent optimiser (learning rate 1.0, minimum step $10^{-4}$, up to 200 iterations) and a three-level pyramid (shrink factors 4, 2, 1; smoothing 2, 1, 0 mm), initialised from scanner coordinates. The registered result was kept only when mutual information improved over header-based alignment; otherwise the case fell back to header-based resampling and was flagged. FLAIR was resampled onto the DWI grid with linear interpolation.

**Brain mask and cropping.** The brain mask was the union of DWI > 0 and ADC > 0, followed by binary closing (2 iterations) and slice-wise hole filling, with lesion voxels always counted as brain. All channels were cropped to the bounding box of brain and lesion plus a 4-voxel margin, and the crop box was stored so that predictions map back to native space.

**ADC unit harmonisation.** The ISLES’22 ADC maps use three unit conventions, mixed within each source family. The convention was detected per case from the median brain ADC (above 10: $10^{-6}$ $mm^2/s$; between 0.01 and 10: $10^{-3}$ $mm^2/s$; below 0.01: $mm^2/s$). All maps were converted to $mm^2/s$ and clipped to 0 to $3.5 \times 10^{-3}$ $mm^2/s$.

**Derived diffusion representations.** With $b = 1000$ $s/mm^2$, we computed the exponential ADC, $eADC = \exp(-b \times ADC)$, and the estimated b0 image, $S0 = DWI \times \exp(b \times ADC)$, from the mono-exponential decay model.

**Intensity normalisation.** DWI, FLAIR and estimated b0 were clipped to the 0.5th and 99.5th brain percentiles and z-scored within the brain mask. ADC was kept in physical units ($10^{-3}$ $mm^2/s$) to preserve its meaning across scanners, and eADC lies between 0 and 1 by definition. Voxels outside the brain were set to 0.

**Quality control.** The pipeline rejected any case in which the number of lesion voxels differed between the native and the saved mask, and compared the number of empty masks before and after preprocessing. This check was introduced after an earlier version of the pipeline emptied 47 of the lesion masks. Mutual information before and after FLAIR registration was recorded for every case, and a figure per case showing all channels on the slice with the largest lesion area, with the lesion outline, was reviewed visually.

## 2.3 Lesion burden and data partitioning

For each case, total lesion volume was computed from the expert mask on the native DWI grid (lesion voxels × voxel volume), and lesion count as the number of connected components with 26-connectivity. Cases were assigned to five burden groups by total volume: none (0 mL), under 1 mL, 1 to 10 mL, 10 to 50 mL, and 50 mL or more.

Fifty cases were drawn as a locked internal test set with a stratified shuffle split on burden group, and the remaining 200 development cases were split into five folds of 40 with stratified k-fold on burden group (seed 42; Table 1). Burden groups too small for stratification were merged with their nearest neighbour for splitting only. The same split was used for every network and input representation. The 50 locked cases are referred to as the held-out internal test set, to distinguish them from the official ISLES’22 test set.

**Table 1.** Lesion burden groups across the data split.

| Burden group | All cases | Development (5 folds) | Locked test |
| --- | --- | --- | --- |
| No lesion | 3 | 3 | 0 |
| Under 1 mL | 43 | 34 | 9 |
| 1 to 10 mL | 95 | 76 | 19 |
| 10 to 50 mL | 79 | 63 | 16 |
| 50 mL or more | 30 | 24 | 6 |
| Total | 250 | 200 | 50 |

*Values are numbers of cases. Burden groups are defined by lesion volume (Section 2.3).*

Scanner manufacturer and field strength are missing for many cases, so two source subsets were defined by file provenance: subset A (naming family A, 144 cases) and subset B (family B, 106 cases). These are reported as source subsets and not as named hospitals or scanners, since the metadata cannot confirm the centre behind each subset.

## 2.4 Networks and input representations

Both networks used MONAI’s DynUNet [25], a U-Net with nnU-Net-style configuration, with instance normalisation, one sigmoid output channel and no deep supervision (Table 2). Besides the dimensionality of their kernels, the two implementations differ in input patch shape, batch size, voxels per batch, number of resolution levels and downsampling scheme. Some of these differences are inherent to a 2D-versus-3D comparison. The experiment is therefore a controlled comparison of 2D and 3D DynUNet implementations under a shared training and evaluation framework, rather than a test of dimensionality as an isolated variable. The 3D network keeps through-slice resolution in its first levels because ISLES’22 DWI slices are 2 to 6.5 mm thick, several times the in-plane voxel size.

**Table 2.** Network configurations.

| Setting | 3D U-Net | 2D U-Net |
| --- | --- | --- |
| Input patch | 32 × 96 × 96 voxels (slices × rows × columns) | 160 × 160 pixels, one axial slice |
| Batch size | 2 patches | 16 slices |
| Voxels per batch | 589,824 | 409,600 |
| Resolution levels | 5 | 6 |
| Filters per level | 32, 64, 128, 256, 320 | 32, 64, 128, 256, 320, 320 |
| Kernels | 1 × 3 × 3 in the first two levels, 3 × 3 × 3 below | 3 × 3 throughout |
| Downsampling | In-plane only at level 2, then all three axes | 2 × 2 at every level |

*Both networks are MONAI DynUNet implementations with instance normalisation, one sigmoid output channel and no deep supervision (Section 2.4).*

Four input representations were compared: a baseline of DWI and ADC (dwi_adc); DWI, ADC and registered FLAIR (dwi_adc_flair); DWI and exponential ADC (dwi_eadc); and DWI, ADC and an estimated b0 image (dwi_adc_b0).

## 2.5 Training

Each run trained on the 160 training cases of one fold and selected its checkpoint on the 40 validation cases of that fold, giving 40 runs (2 networks × 4 representations × 5 folds). Every volume was zero-padded to at least 32 × 160 × 160 voxels. Half of the patches were centred on a randomly chosen lesion voxel and half on a random voxel; cases without lesions always gave random patches. Augmentation comprised left-right and front-back flips (probability 0.5 each) and intensity scaling (factor 0.9 to 1.1) and shift (−0.1 to 0.1), each with probability 0.5, applied only inside the brain to the z-scored channels (DWI, FLAIR, estimated b0). Patch sampling was seeded by run seed, epoch and sample index.

The loss was Dice plus binary cross-entropy (MONAI DiceCELoss, Dice computed over the batch). Optimisation used AdamW (initial learning rate $3 \times 10^{-4}$, weight decay $10^{-5}$) with polynomial decay to zero (power 0.9) over 20,000 iterations (200 epochs of 100 iterations), gradient clipping at norm 12 and mixed-precision training. Validation ran every 10 epochs, and early stopping ended a run after 8 validations without improvement, never before epoch 100.

Training ran on single NVIDIA Tesla T4 GPUs (15.6 GB) on the free tier of Google Colab with PyTorch 2.11.0 and MONAI 1.6.1. To fit daily GPU limits, folds were distributed over four Colab accounts running identical code, settings and software and reading the same preprocessed data. Checkpoints were saved at every validation so that interrupted sessions resumed from the last validation. GPU convolution kernels were selected for speed (cuDNN benchmark mode), so repeated runs with the same seed may differ slightly.

## 2.6 Inference, model selection and metrics

Each model predicted whole volumes with overlapping sliding windows (50% overlap, Gaussian weighting): 32 × 96 × 96 windows for the 3D network, and 160 × 160 windows on every axial slice for the 2D network, with slices stacked back into a volume. Voxels with a sigmoid probability of 0.5 or higher counted as lesion. No post-processing was applied. The checkpoint with the highest mean of case-averaged Dice and case-averaged lesion-wise F1 on the validation cases was kept.

Per-case metrics were defined as follows. Dice was 2 × overlap / (predicted voxels + true voxels), and equalled 1 when both masks were empty. For lesion-wise F1, lesions were taken as connected components (26-connectivity). A true lesion counted as detected when any predicted voxel touched it, and a predicted component touching no true lesion counted as a false positive. F1 was 2TP / (2TP + FP + FN), and equalled 1 when both masks were empty. We also recorded the absolute difference between predicted and true component counts, the absolute difference between predicted and true lesion volume (mL), and the inference time in seconds per case on the T4 GPU, measured with GPU synchronisation.

For the locked test set, the five fold models of each setup predicted every test case, and their probabilities were averaged before thresholding at 0.5. The test set was used once, after all 40 training runs had finished and no model choice remained open.

### 2.7 Follow-up experiments

**Training budget.** One 2D U-Net (dwi_adc, fold 0, seed 0) was trained for 400 epochs, with the polynomial schedule stretched over 40,000 iterations and early stopping disabled, to test whether the 200-epoch budget limited the 2D network. All other settings were unchanged.

**Bidirectional source transfer.** Both networks with dwi_adc_flair, the input with the highest development Dice in the 3D network, were trained on the development cases of one source subset and tested on all development cases of the other (A → B and B → A). Subset A holds 118 development cases (117 with a lesion) and subset B 82 (80 with a lesion). Within the training subset, 18 cases of subset A and 13 of subset B served as validation cases for checkpoint selection, leaving 100 and 69 training cases. The locked test set was not used. Because the subsets also differ in size and lesion burden, this experiment is a bidirectional source-transfer evaluation and not a test of generalisation across hospitals or scanners. These four runs and the budget run used PyTorch 2.14.1 with the same MONAI version and GPU type.

### 2.8 Statistical analysis

Cross-validation provides one out-of-fold prediction per development case for each setup, so all comparisons were paired by case. The main analysis used the 197 development cases and 50 test cases that contain a lesion; the three development cases without a lesion were reported separately, since Dice and lesion-wise F1 are fixed at 0 or 1 for them [22, 23]. Each setup was compared with the baseline (3D U-Net, dwi_adc) using paired Wilcoxon signed-rank tests with Holm correction over the seven comparisons per metric [26]. The 3D and 2D networks were also compared at the same input, with Holm correction over the four pairs. Effect sizes are median paired differences with 95% bootstrap confidence intervals (10,000 resamples of cases). Agreement between predicted and true lesion volume was assessed with the intraclass correlation coefficient ICC(2,1) [27] and Bland-Altman analysis [28]. Results by burden group and source subset are descriptive: no model of the interaction between network, input and lesion burden was fitted, so burden-group patterns are not interpreted as interaction effects. In the source-transfer evaluation, the two networks were compared on the same target cases with paired Wilcoxon tests and Holm correction over four tests; differences from the cross-validation scores are reported descriptively. Analyses were run in Python with SciPy.

### 2.9 Use of generative AI

Claude (Anthropic), a large language model, was used as an AI-assisted tool during the preparation of this manuscript. All AI-generated suggestions were reviewed and critically evaluated by the authors, who take full responsibility for the content, accuracy and integrity of the manuscript.

## 3. Results

### 3.1 Preprocessing and data

All 250 cases passed every check, with no lesion voxels lost; the three empty masks in the source data remained the only empty masks after preprocessing. Rigid FLAIR registration increased mutual information over header-based alignment and was accepted in 228 cases. In the other 22 cases it did not, and FLAIR was resampled using header-based alignment; the alignment of these cases therefore rests on the scanner header geometry rather than on registration. Mutual information gain was the acceptance criterion, and registration error was not measured quantitatively. ADC was stored in $mm^2/s$ in 106 cases, in $10^{-3}$ $mm^2/s$ in 68 and in $10^{-6}$ $mm^2/s$ in 76. After harmonisation, the median brain ADC of every case lay between 0.77 and $1.35 \times 10^{-3}$ $mm^2/s$ (median $0.905 \times 10^{-3}$ $mm^2/s$). The pipeline took 42.8 minutes on 4 CPU workers, and an independent second run reproduced the same cases, burden groups, splits and registration outcomes. The burden distribution of the split is given in Table 1.

Scanner metadata were incomplete. JSON sidecars named a manufacturer for 129 cases (125 Philips, 4 Siemens) and a field strength of 3T for 144 cases, all in subset A. None of the 106 subset B cases carried manufacturer or field strength.

All 22 header-aligned cases were reviewed visually (Supporting Information, Table S5 and Figs. S1–S22). For each case, a figure showed DWI, the resampled FLAIR, a colour overlay and FLAIR edges on DWI at three slice levels, with the lesion outline. Alignment was judged acceptable when the brain outline, ventricles and cortical edges of FLAIR matched DWI without a systematic offset; small edge mismatches attributable to the different contrast of the two sequences were accepted. Most cases met this criterion. One case (sub-strokecase0210, development set, subset B) showed a visible offset of the whole brain. All 22 cases, including sub-strokecase0210, were retained in all analyses. All 22 cases contain a lesion (17 development, 5 test). In the 3D network, the Dice difference between dwi_adc_flair and dwi_adc was +0.006 in the 17 flagged development cases and +0.014 in the other 180, and −0.010 in the 5 flagged test cases against +0.005 in the other 45, so the FLAIR results did not depend clearly on these cases.

## 3.2 Training

All 40 runs completed. Validation Dice averaged over folds ranged from 0.759 to 0.772 for the 3D setups and from 0.683 to 0.696 for the 2D setups (Supporting Information, Tables S2 and S3). Folds differed more than inputs: mean validation Dice by fold ranged from 0.662 (fold 3) to 0.784 (fold 1). Early stopping ended 21 of the 40 runs (8 of 20 for the 3D network, 13 of 20 for the 2D network). Validation curves of the 3D network flattened after about epoch 100, while the 2D curves were noisier and lower (Fig. 2).

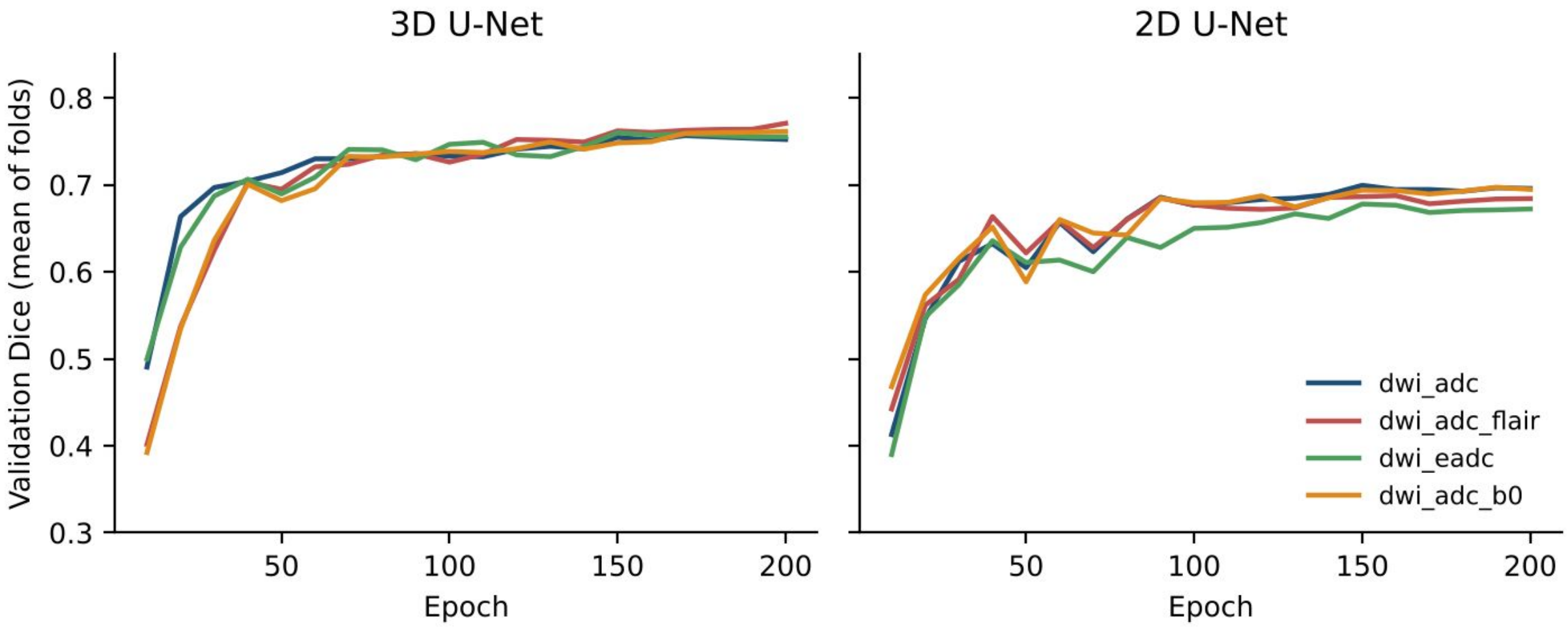

**Fig. 2** Mean validation Dice over the five folds at each validation point. A run that stopped early keeps its last score for the remaining epochs.

## 3.3 Network and input representation on the development set

Table 3 shows the out-of-fold results on the 197 development cases with a lesion, and Table 4 the paired comparisons with the baseline.

**Table 3.** Out-of-fold results on the 197 development cases with a lesion.

| Network | Input | Dice | Lesion-wise F1 | Lesion count difference | Volume difference (mL) |
| --- | --- | --- | --- | --- | --- |
| 3D U-Net | dwi_adc | 0.756 ± 0.209 | 0.694 ± 0.234 | 4.74 | 5.71 |
| 3D U-Net | dwi_adc_flair | 0.769 ± 0.193 | 0.698 ± 0.209 | 4.60 | 6.18 |
| 3D U-Net | dwi_eadc | 0.760 ± 0.210 | 0.701 ± 0.226 | 4.54 | 5.88 |
| 3D U-Net | dwi_adc_b0 | 0.765 ± 0.203 | 0.694 ± 0.230 | 4.65 | 5.51 |
| 2D U-Net | dwi_adc | 0.707 ± 0.235 | 0.526 ± 0.212 | 6.69 | 6.06 |
| 2D U-Net | dwi_adc_flair | 0.694 ± 0.238 | 0.525 ± 0.232 | 7.07 | 6.69 |

| Network | Input | Dice | Lesion-wise F1 | Lesion count difference | Volume difference (mL) |
|---|---|---|---|---|---|
| 2D U-Net | dwi_eadc | 0.694 ± 0.224 | 0.518 ± 0.217 | 7.42 | 6.37 |
| 2D U-Net | dwi_adc_b0 | 0.702 ± 0.236 | 0.508 ± 0.218 | 7.30 | 5.85 |

*Dice and lesion-wise F1 are mean ± SD. Lesion count and volume differences are mean absolute differences between predicted and true values.*

**Table 4.** Paired comparison of each setup with the baseline (3D U-Net, dwi_adc) on the development set.

| Network | Input | Dice, median difference (95% CI) | Holm p | F1, median difference (95% CI) | Holm p |
|---|---|---|---|---|---|
| 3D U-Net | dwi_adc_flair | 0.000 (−0.002 to 0.004) | 0.286 | 0.000 (0.000 to 0.000) | 1.000 |
| 3D U-Net | dwi_eadc | 0.002 (−0.001 to 0.008) | 0.286 | 0.000 (0.000 to 0.000) | 1.000 |
| 3D U-Net | dwi_adc_b0 | 0.001 (−0.002 to 0.005) | 0.286 | 0.000 (0.000 to 0.000) | 1.000 |
| 2D U-Net | dwi_adc | −0.025 (−0.031 to −0.018) | < 0.001 | −0.133 (−0.162 to −0.095) | < 0.001 |
| 2D U-Net | dwi_adc_flair | −0.026 (−0.038 to −0.017) | < 0.001 | −0.106 (−0.167 to −0.075) | < 0.001 |
| 2D U-Net | dwi_eadc | −0.032 (−0.043 to −0.021) | < 0.001 | −0.129 (−0.190 to −0.104) | < 0.001 |
| 2D U-Net | dwi_adc_b0 | −0.022 (−0.034 to −0.015) | < 0.001 | −0.136 (−0.168 to −0.091) | < 0.001 |

*Paired Wilcoxon signed-rank tests with Holm correction over seven comparisons per metric; 95% bootstrap confidence intervals of the median paired difference (10,000 resamples).*

Within the 3D network, no input representation differed from dwi_adc: the mean paired Dice difference was +0.013 for FLAIR, +0.009 for estimated b0 and +0.004 for eADC, with Holm-adjusted p values of 0.28 or higher. Every 2D setup scored below the 3D baseline on both metrics. At the same input, the 3D network scored higher than the 2D network in all four pairs (Holm $p < 0.001$ for both metrics), with median paired differences of 0.025 to 0.037 in Dice and 0.100 to 0.144 in lesion-wise F1. Of the three development cases without a lesion, the 3D baseline and the 3D FLAIR setup predicted no lesion in any case, the other two 3D setups produced false-positive components in one case each, and all four 2D setups produced false positives in all three cases.

### 3.4 Lesion burden on the development set

Descriptively, both networks scored lower on small lesions, and the drop was larger for the 2D network (Fig. 3, Table 5). For lesions under 1 mL, the 3D baseline reached a lesion-wise F1 of 0.711 and the 2D baseline 0.346. The Dice difference between the networks narrowed as lesions grew, to about 0.015 for lesions of 10 to 50 mL. The 3D FLAIR setup reached the highest lesion-wise F1 for lesions under 1 mL (0.771, against 0.711 for dwi_adc); this subgroup comparison of 34 cases was not tested, and none of the burden-group differences were tested formally.

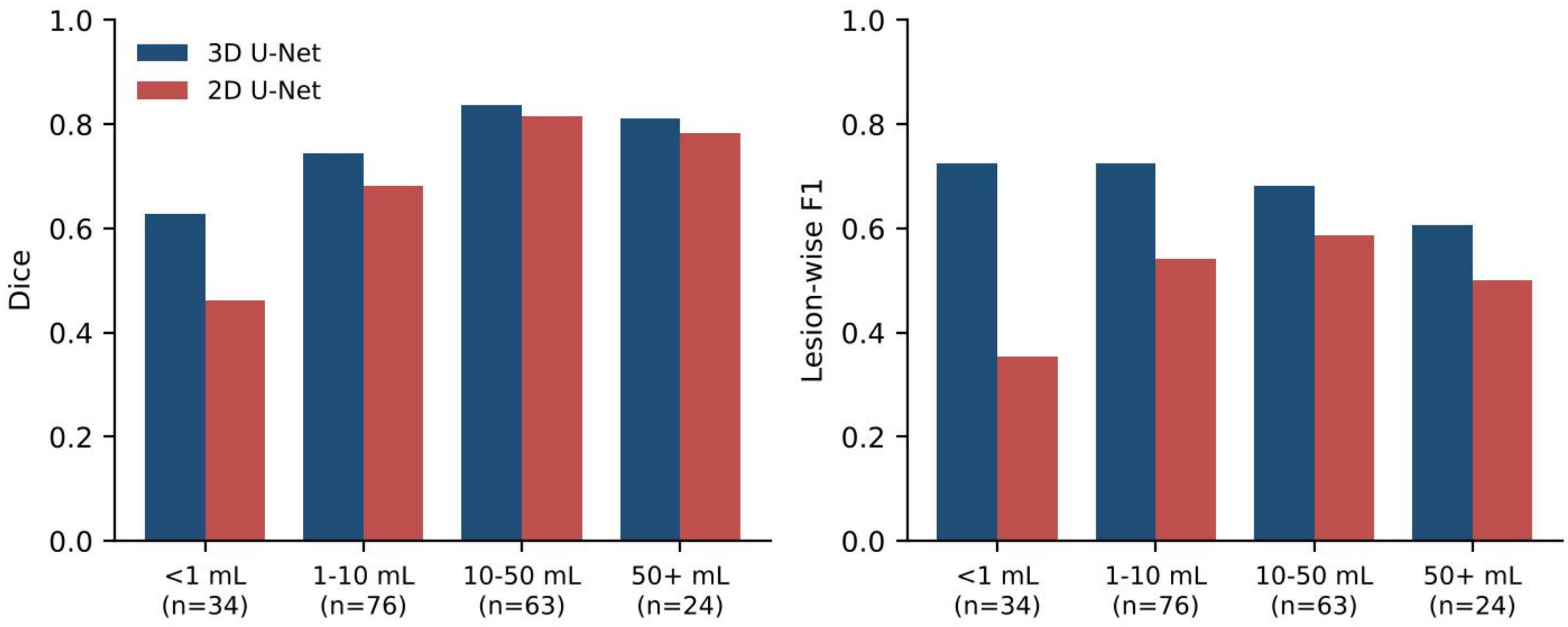

**Fig. 3** Development-set Dice (left) and lesion-wise F1 (right) by lesion burden group, averaged over the four input representations of each network.

**Table 5.** Development-set Dice / lesion-wise F1 by burden group (mean over cases).

| Network | Input | Under 1 mL (n = 34) | 1 to 10 mL (n = 76) | 10 to 50 mL (n = 63) | 50 mL or more (n = 24) |
| --- | --- | --- | --- | --- | --- |
| 3D U-Net | dwi_adc | 0.622 / 0.711 | 0.734 / 0.716 | 0.835 / 0.686 | 0.805 / 0.617 |
| 3D U-Net | dwi_adc_flair | 0.632 / 0.771 | 0.757 / 0.721 | 0.837 / 0.663 | 0.817 / 0.616 |
| 3D U-Net | dwi_eadc | 0.631 / 0.715 | 0.739 / 0.736 | 0.839 / 0.689 | 0.801 / 0.603 |
| 3D U-Net | dwi_adc_b0 | 0.624 / 0.702 | 0.746 / 0.724 | 0.840 / 0.693 | 0.825 / 0.587 |
| 2D U-Net | dwi_adc | 0.455 / 0.346 | 0.704 / 0.556 | 0.820 / 0.594 | 0.774 / 0.507 |
| 2D U-Net | dwi_adc_flair | 0.432 / 0.370 | 0.681 / 0.555 | 0.815 / 0.574 | 0.791 / 0.521 |
| 2D U-Net | dwi_eadc | 0.495 / 0.364 | 0.660 / 0.520 | 0.811 / 0.605 | 0.773 / 0.500 |
| 2D U-Net | dwi_adc_b0 | 0.466 / 0.335 | 0.686 / 0.537 | 0.813 / 0.578 | 0.796 / 0.477 |

*Values are Dice / lesion-wise F1 (mean over cases) from out-of-fold predictions on the 197 development cases with a lesion. Burden groups are defined in Section 2.3.*

By source subset, Dice was higher on subset B than on subset A for every setup (Supporting Information, Table S4). The 2D network had a lower lesion-wise F1 on subset B (about 0.47) than on subset A (0.53 to 0.57), while the 3D network stayed near 0.70 on both. These comparisons do not account for differences in lesion burden between the subsets.

### 3.5 Locked test set

Table 6 shows the fold-ensemble results on the 50 locked test cases, all of which contain a lesion (9 under 1 mL, 19 of 1 to 10 mL, 16 of 10 to 50 mL and 6 of 50 mL or more).

**Table 6.** Locked test results (fold ensembles, 50 cases) next to the development results.

| Network | Input | Test Dice | Test lesion-wise F1 | Development Dice | Development F1 |
| --- | --- | --- | --- | --- | --- |
| 3D U-Net | dwi_adc | 0.786 | 0.714 | 0.756 | 0.694 |
| 3D U-Net | dwi_adc_flair | 0.790 | 0.718 | 0.769 | 0.698 |
| 3D U-Net | dwi_eadc | 0.782 | 0.703 | 0.760 | 0.701 |
| 3D U-Net | dwi_adc_b0 | 0.787 | 0.702 | 0.765 | 0.694 |
| 2D U-Net | dwi_adc | 0.748 | 0.608 | 0.707 | 0.526 |
| 2D U-Net | dwi_adc_flair | 0.762 | 0.639 | 0.694 | 0.525 |
| 2D U-Net | dwi_eadc | 0.731 | 0.624 | 0.694 | 0.518 |
| 2D U-Net | dwi_adc_b0 | 0.765 | 0.663 | 0.702 | 0.508 |

*Test values are means over 50 cases. Development values are means over the 197 development cases with a lesion, from single fold models.*

The 3D network scored higher than the 2D network at every input. The mean paired differences on the test set were 0.022 to 0.050 in Dice and 0.039 to 0.106 in lesion-wise F1, smaller than on the development set (0.049 to 0.074 and 0.167 to 0.186). Within the 3D network, the four inputs stayed within 0.008 in Dice and 0.016 in lesion-wise F1. Within the 2D network the spread was larger, and estimated b0 scored highest, which differs from the development ordering. Test scores were higher than development scores for every setup; the test predictions came from five-model ensembles and the test set has a different mix of lesion sizes, and the present data do not separate these two factors.

**Table 7.** Paired comparison of each setup with the baseline (3D U-Net, dwi_adc) on the locked test set.

| Network | Input | Dice, median difference (95% CI) | Holm p | F1, median difference (95% CI) | Holm p |
| --- | --- | --- | --- | --- | --- |
| 3D U-Net | dwi_adc_flair | −0.003 (−0.008 to 0.000) | 0.908 | 0.000 (0.000 to 0.012) | 1.000 |
| 3D U-Net | dwi_eadc | −0.005 (−0.009 to 0.000) | 0.159 | 0.000 (−0.003 to 0.000) | 1.000 |
| 3D U-Net | dwi_adc_b0 | 0.000 (−0.002 to 0.003) | 0.908 | 0.000 (0.000 to 0.000) | 1.000 |
| 2D U-Net | dwi_adc | −0.017 (−0.043 to −0.009) | $< 0.001$ | −0.045 (−0.167 to 0.000) | 0.031 |
| 2D U-Net | dwi_adc_flair | −0.015 (−0.034 to −0.003) | 0.024 | −0.038 (−0.105 to 0.000) | 0.017 |

| Network | Input | Dice, median difference (95% CI) | Holm p | F1, median difference (95% CI) | Holm p |
| --- | --- | --- | --- | --- | --- |
| 2D U-Net | dwi_eadc | −0.028 (−0.048 to −0.013) | < 0.001 | −0.072 (−0.127 to 0.000) | 0.015 |
| 2D U-Net | dwi_adc_b0 | −0.019 (−0.035 to −0.011) | < 0.001 | 0.000 (−0.061 to 0.000) | 0.319 |

*Paired Wilcoxon signed-rank tests with Holm correction over seven comparisons per metric; 95% bootstrap confidence intervals of the median paired difference.*

Within the 3D network, no input differed from dwi_adc on the test set (Holm $p \geq 0.16$ for Dice and 1.0 for lesion-wise F1). Every 2D setup scored below the 3D baseline in Dice (Holm $p \leq 0.024$), and three of the four 2D setups also in lesion-wise F1 (Holm p 0.015 to 0.031); the 2D setup with estimated b0 did not differ in lesion-wise F1 (Holm p 0.32). At the same input, the 3D network scored higher in Dice for all four inputs (Holm $p < 0.001$), and in lesion-wise F1 for dwi_adc, FLAIR and eADC (Holm p 0.022 to 0.023) but not for estimated b0 (difference 0.039, Holm p 0.17). Many median F1 differences are zero because many cases score the same in both setups.

**Table 8.** Locked test Dice / lesion-wise F1 by burden group (mean over cases).

| Network | Input | Under 1 mL (n = 9) | 1 to 10 mL (n = 19) | 10 to 50 mL (n = 16) | 50 mL or more (n = 6) |
| --- | --- | --- | --- | --- | --- |
| 3D U-Net | dwi_adc | 0.664 / 0.722 | 0.775 / 0.714 | 0.844 / 0.697 | 0.852 / 0.747 |
| 3D U-Net | dwi_adc_flair | 0.638 / 0.732 | 0.790 / 0.727 | 0.844 / 0.691 | 0.870 / 0.740 |
| 3D U-Net | dwi_eadc | 0.660 / 0.685 | 0.771 / 0.725 | 0.837 / 0.690 | 0.850 / 0.692 |
| 3D U-Net | dwi_adc_b0 | 0.682 / 0.696 | 0.766 / 0.718 | 0.842 / 0.683 | 0.862 / 0.709 |
| 2D U-Net | dwi_adc | 0.581 / 0.445 | 0.760 / 0.679 | 0.792 / 0.619 | 0.841 / 0.598 |
| 2D U-Net | dwi_adc_flair | 0.611 / 0.557 | 0.755 / 0.708 | 0.820 / 0.638 | 0.852 / 0.544 |
| 2D U-Net | dwi_eadc | 0.569 / 0.598 | 0.726 / 0.664 | 0.791 / 0.610 | 0.830 / 0.574 |
| 2D U-Net | dwi_adc_b0 | 0.643 / 0.588 | 0.764 / 0.720 | 0.806 / 0.647 | 0.843 / 0.636 |

*Values are Dice / lesion-wise F1 (mean over cases) for the fold ensembles on the 50 locked test cases. Burden groups are defined in Section 2.3.*

The test set showed the same descriptive burden pattern as the development set (Table 8). For lesions under 1 mL, lesion-wise F1 was 0.45 to 0.60 for the 2D setups and 0.69 to 0.73 for the 3D setups, and the Dice difference between networks narrowed as lesions grew. By source subset (26 test cases from A, 24 from B), Dice was higher on subset B for every setup: 0.82 to 0.83 against 0.74 to 0.76 for the 3D network, and 0.79 to 0.82 against 0.68 to 0.72 for the 2D network.

### 3.6 Lesion volume agreement

All setups underestimated lesion volume on average, by 3.4 to 4.8 mL on the development set and 2.6 to 3.7 mL on the test set (Supporting Information, Table S6). Large lesions drove this: in the 3D baseline, the mean development bias was −0.04 mL for lesions under 1 mL and −28.6 mL for lesions of 50 mL or more, and the 2D baseline showed the same pattern (+0.22 mL and −32.9 mL; Fig. 4). Agreement was higher on the test set, which holds fewer large lesions. Volume agreement did not separate the networks or the inputs.

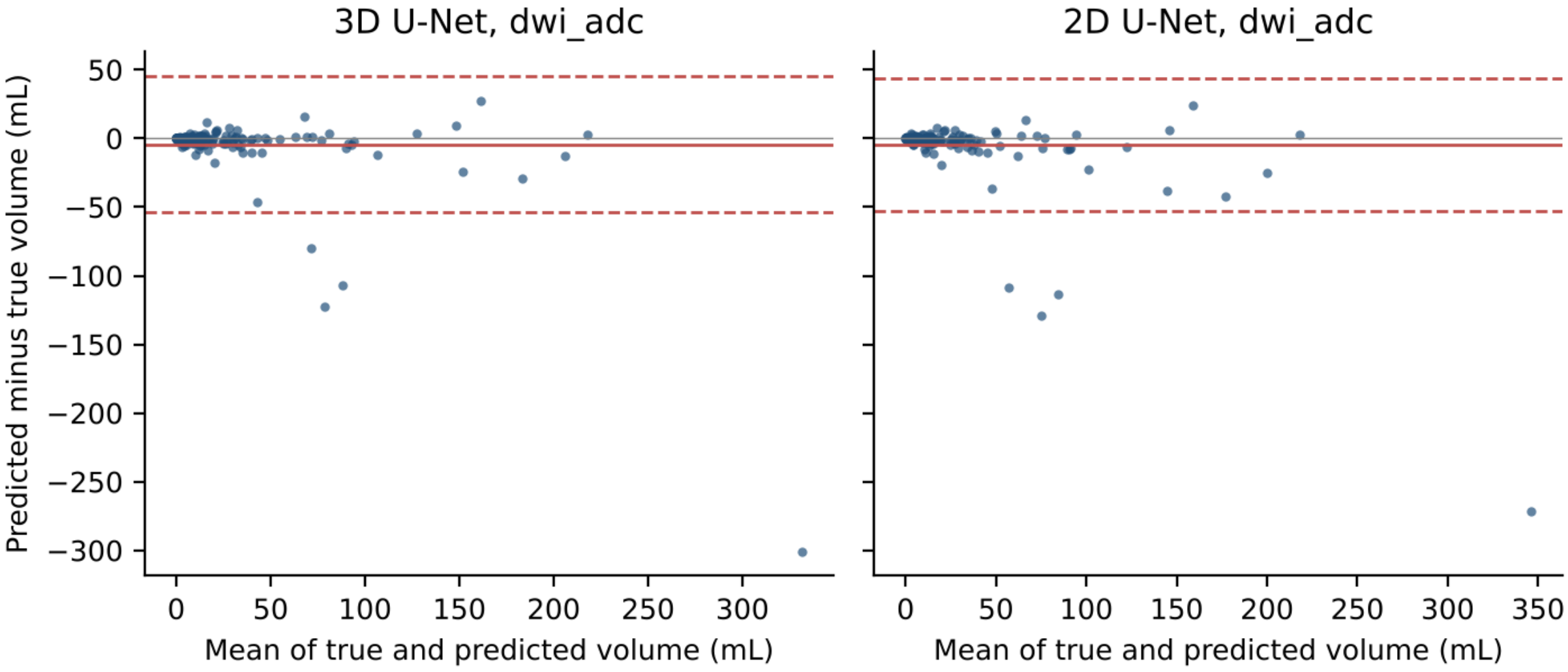

**Fig. 4** Bland-Altman plots of predicted against true lesion volume for the 3D (left) and 2D (right) baselines on the 197 development cases with a lesion. Solid line: mean bias; dashed lines: 95% limits of agreement.

### 3.7 Training budget of the 2D network

With 400 epochs, the 2D network reached its best checkpoint at epoch 310, with a validation Dice of 0.758 and a lesion-wise F1 of 0.613 on the 40 fold-0 validation cases (Fig. 5). At 200 epochs, the same setup reached 0.719 Dice on fold 0, and the 3D U-Net with dwi_adc reached 0.784. The fold-0 Dice difference between networks therefore fell from 0.065 to 0.026. The lesion-wise F1 of 0.613 lay above the 2D fold means of the main experiment (0.500 to 0.518) and below the 3D fold means (0.693 to 0.703). The validation curve was noisy, with Dice changing by up to 0.04 between neighbouring validations after epoch 200, and the longer run had 40 validation points instead of 20, so part of the gain reflects selection of the best of more noisy scores. The last checkpoint (epoch 400) scored 0.744 Dice and 0.561 lesion-wise F1. The run took 0.89 GPU hours, against about 0.38 hours for a 200-epoch 2D run.

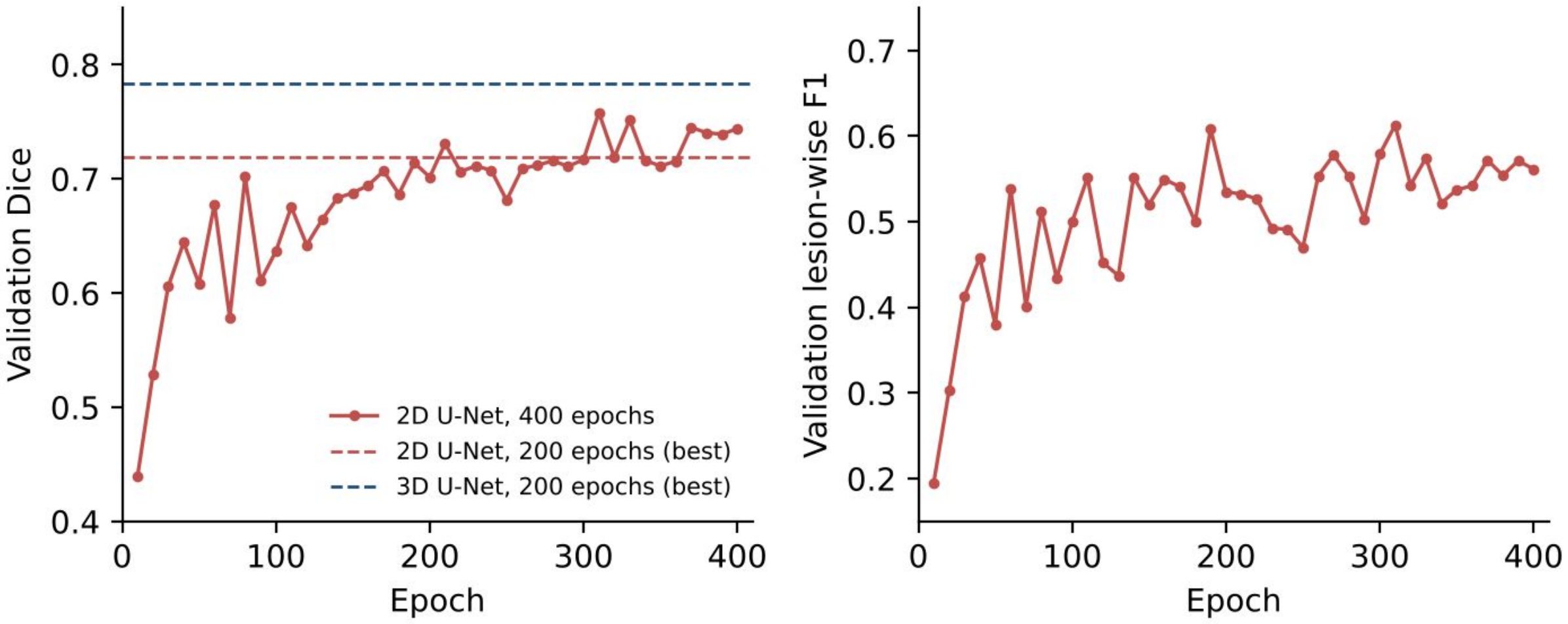

**Fig. 5** Validation Dice (left) and lesion-wise F1 (right) of the 2D U-Net (dwi_adc, fold 0) trained for 400 epochs. Dashed lines show the best fold-0 validation Dice of the 2D and 3D networks at 200 epochs.

### 3.8 Bidirectional source-transfer evaluation

Both networks scored lower when trained on one source subset and tested on the other than the cross-validation models scored on the same cases (Table 9, Fig. 6). These differences from cross-validation are descriptive. The cross-validation models were trained on 160 cases that included cases from the target subset, whereas the source-transfer models were trained on 100 or 69 cases from the other subset, and the subsets differ in lesion burden, so the differences combine source effects with training-set size and case composition. The 3D runs trained for the full 200 epochs (best epochs 190 and 170); the 2D runs stopped early at epochs 140 and 160 (best epochs 60 and 80).

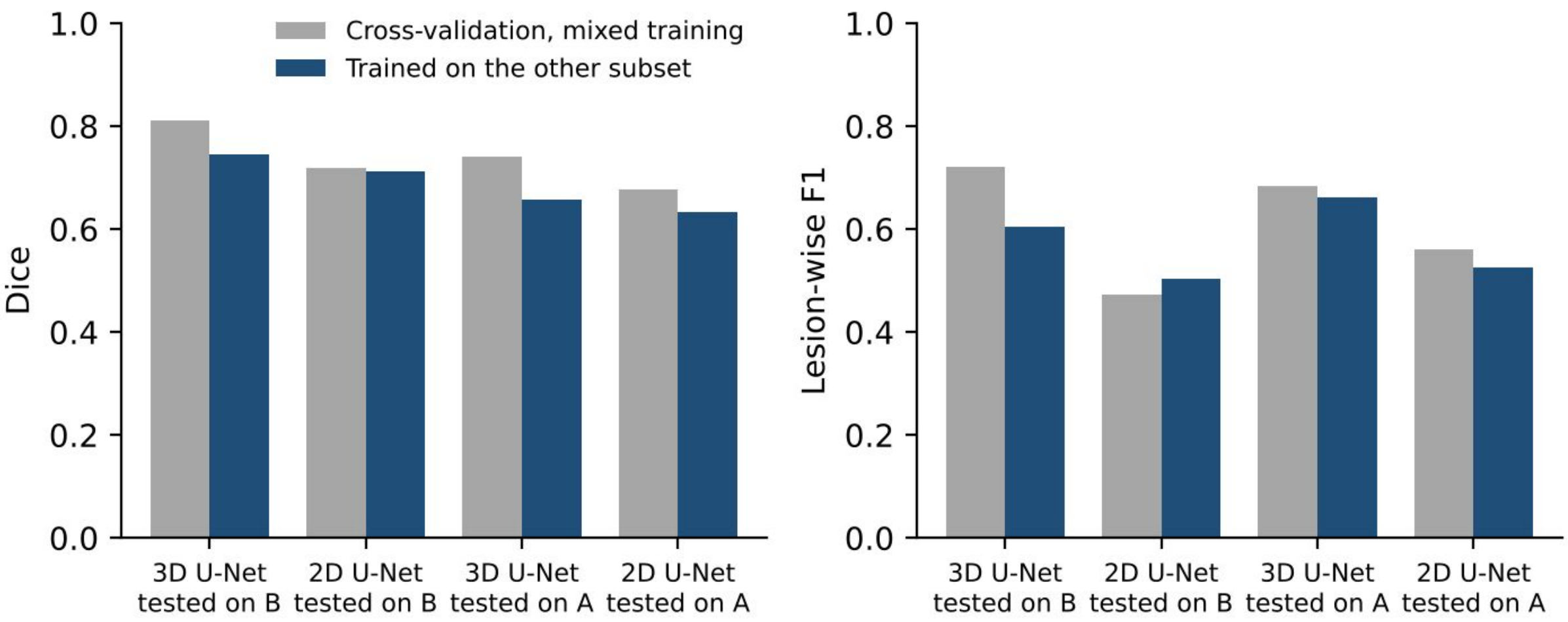

**Fig. 6** Dice (left) and lesion-wise F1 (right) of dwi_adc_flair models trained on the other source subset, compared with out-of-fold cross-validation scores on the same target cases.

**Table 9.** Source-transfer results for dwi_adc_flair on the target cases with a lesion.

| Train → test | Network | Dice | Lesion-wise F1 | Cross-validation Dice | Cross-validation F1 | Volume bias (mL) |
| --- | --- | --- | --- | --- | --- | --- |
| A → B | 3D U-Net | 0.745 ± 0.192 | 0.605 ± 0.247 | 0.810 | 0.720 | +3.40 |
| A → B | 2D U-Net | 0.712 ± 0.227 | 0.504 ± 0.224 | 0.719 | 0.473 | −1.94 |
| B → A | 3D U-Net | 0.657 ± 0.279 | 0.662 ± 0.231 | 0.740 | 0.683 | −13.19 |
| B → A | 2D U-Net | 0.633 ± 0.265 | 0.525 ± 0.188 | 0.678 | 0.560 | −11.86 |

*Dice and lesion-wise F1 are mean ± SD over 80 (A → B) or 117 (B → A) target cases. Cross-validation values are out-of-fold scores of the same setup on the same cases.*

Descriptively, the 3D network lost more against its cross-validation score than the 2D network: 0.065 Dice and 0.115 lesion-wise F1 on subset B, and 0.083 Dice and 0.021 lesion-wise F1 on subset A. The 2D network lost 0.007 and 0.045 Dice, and its lesion-wise F1 changed by +0.031 on subset B and −0.035 on subset A. The inferential comparison is between the two networks on the same target cases (3D minus 2D). The 3D network had a significantly higher lesion-wise F1 than the 2D network in both directions (A → B: mean difference 0.101, median 0.074, 95% CI 0.023 to 0.133, Holm $p = 0.007$; B → A: mean difference 0.137, median 0.121, 95% CI 0.095 to 0.143, Holm $p < 0.001$). Its Dice advantage was significant for B → A (mean difference 0.023, median 0.019, 95% CI 0.002 to 0.026, Holm $p = 0.006$) but not for A → B (mean difference 0.034, median 0.015, 95% CI −0.002 to 0.041, Holm $p = 0.061$).

Models trained on subset B performed poorly on the smallest lesions of subset A (Dice 0.267 for the 3D network and 0.248 for the 2D network, 12 cases) and undersegmented its large infarcts, with a mean volume bias of −65.3 mL (3D) and −60.7 mL (2D) for lesions of 50 mL or more (Supporting Information, Table S7). Subset B holds only 4 development cases of 50 mL or more, so models trained on it saw few large infarcts. In the cases without a lesion, the 3D network produced false positives in 1 of 2 subset B cases and none in the single subset A case, and the 2D network in all three.

### 3.9 Computational cost

The 40 main runs used 20.5 GPU hours: 0.63 hours per run for the 3D network and 0.39 hours for the 2D network. Inference took 0.54 seconds per case for the 3D network and 0.11 seconds for the 2D network. Peak GPU memory averaged 1.17 GB and 1.01 GB. The five follow-up runs used a further 2.9 GPU hours.

# 4. Discussion

This study compared 2D and 3D DynUNet implementations and four diffusion input representations for ischemic stroke lesion segmentation on ISLES’22 under a shared preprocessing, training and evaluation framework. Three findings stand out. The 3D implementation outperformed the 2D implementation at every input, on the development set and on the locked test set. Adding FLAIR, exponential ADC or an estimated b0 image to DWI and ADC did not significantly change the performance of the 3D network. The difference between networks was larger in lesion detection than in voxel overlap and, descriptively, largest for small lesions.

## 4.1 3D and 2D DynUNet implementations

The 3D network scored higher than the 2D network in all 20 paired fold-level comparisons, in all four case-paired development comparisons and in Dice for all four inputs on the test set. The gap was wider in lesion-wise F1 than in Dice, which indicates that the 2D network mainly missed lesions or produced spurious components rather than outlining detected lesions less precisely. This is consistent with the false positives that every 2D setup produced in the cases without a lesion. A plausible explanation is that a 2D network must decide from a single slice whether a small hyperintensity is an infarct, noise or artefact, whereas a 3D network can check whether the finding continues on neighbouring slices. The 3D configuration used here kept in-plane kernels and in-plane downsampling in its first levels, which respects the thick slices of clinical DWI. This may explain why it was not affected by the anisotropy problem described for 3D methods in general [16]. Most published stroke segmentation models use 2D inputs [6, 7]; the present results suggest that, under matched training, a 3D network configured for thick slices detects small lesions more reliably. Because the two implementations also differ in patch shape, batch size, depth and downsampling, these results describe the two DynUNet implementations studied here and do not attribute the difference to dimensionality alone.

Doubling the 2D training budget closed about 60% of the fold-0 Dice gap, so the standard budget limited the 2D network somewhat. The 2D network at 400 epochs still scored below the 3D network at 200 epochs, and part of its gain reflects selection among more noisy validation scores. Training length therefore appears to explain only part of the difference between the networks, although this conclusion rests on one fold and one seed. The 3D network required about 1.6 times more training time and about 5 times more inference time per case, both of which remain small in absolute terms (0.63 GPU hours per run and 0.54 seconds per case).

## 4.2 Input representation

None of the three added or transformed inputs improved the 3D network significantly, on either the development set or the test set. For exponential ADC and estimated b0, this is not unexpected: both are deterministic functions of DWI and ADC, so a network that receives DWI and ADC can in principle learn equivalent features. FLAIR, by contrast, carries independent information. Its limited benefit here may reflect that acute lesions are visible on FLAIR in only part of patients [8], that 22 cases kept header-based alignment and at least one was clearly misaligned, or that DWI and ADC already provide most of the information needed to delineate an acute infarct. The results agree with the choice of DWI and ADC alone by two leading ISLES’22 teams [5, 20]. The higher lesion-wise F1 of the 3D FLAIR setup for lesions under 1 mL on the development set (0.771 against 0.711) was not tested, did not replicate clearly on the test set, and should be regarded as a hypothesis for further work. In the 2D network, the input ordering changed between the development and test sets, which suggests that differences between inputs there are within the variation between runs.

## 4.3 Lesion burden

Descriptively, small lesions were the main source of error for both networks and accounted for much of the difference between them. For lesions under 1 mL, the 2D network detected far fewer lesions than the 3D network on both the development set and the test set, while for lesions above 10 mL the networks differed little in Dice. Reported as a single averaged Dice, the 2D network would appear only moderately worse than the 3D network (0.05 to 0.08 in mean Dice at the same input on the development set); lesion-wise F1 and burden-stratified reporting show that the difference is much larger for the lesions that are hardest to detect. This supports the recommendation to choose metrics with the size of target structures in mind [21]. No model of the interaction between network and lesion burden was fitted, so these patterns are descriptive and should not be read as an established interaction effect. Analyses by lesion size remain uncommon in this literature [6]. Training objectives that reward instance detection, such as blob loss [24], are a candidate for reducing the small-lesion deficit of the 2D network and were not tested here. Volume agreement, in contrast, was dominated by large lesions, which all setups underestimated, and did not separate the networks.

### 4.4 Bidirectional source transfer

In the bidirectional source-transfer evaluation, both networks scored lower than the cross-validation models on the same cases, and in Dice the 3D network lost more. These differences from cross-validation are descriptive. In the paired comparison on the same target cases, the 3D network kept a significantly higher lesion-wise F1 than the 2D network in both directions (Holm $p = 0.007$ for A → B and $p < 0.001$ for B → A), whereas its Dice advantage was significant only for B → A (Holm $p = 0.006$) and not for A → B (Holm $p = 0.061$). The detection advantage of the 3D network therefore held under transfer more consistently than its overlap advantage. The experiment does not isolate a hospital or scanner effect: the transfer models had fewer training cases than the cross-validation models, the subsets differ in lesion burden (subset B holds only 4 development cases of 50 mL or more), and each direction was a single run. The large undersegmentation of big infarcts in subset A by models trained on subset B illustrates how differences in case mix between sources can resemble a source effect. Drops in performance on external data have also been reported for the ISLES’22 winning method [5].

### 4.5 Comparison with ISLES’22 results

The best test results here (Dice 0.790, lesion-wise F1 0.718 for the 3D FLAIR setup) are not directly comparable to the ISLES’22 leaderboard. They were obtained on an internal test set drawn from the training data rather than on the hidden test set, the models were trained on 160 cases per fold rather than on all 250, no post-processing was used, and a single network family was used without the ensembles, pretraining and tuning of challenge entries. The aim of this study was a controlled comparison of design factors, not maximal performance.

### 4.6 Limitations

Several limitations apply. Only one network family was studied, without an nnU-Net reference run, and each configuration was trained with a single seed; variation between folds was larger than the differences between inputs. The 2D and 3D implementations differ in patch shape, batch size, voxels per batch, number of resolution levels and downsampling as well as in dimensionality, so the comparison does not isolate dimensionality as a single variable. Checkpoints were selected on validation scores, which makes cross-validation estimates slightly optimistic, and early stopping ended about half of the runs before the learning rate had fully decayed, more often for the 2D network. The internal test set comes from the same sources as the training data, and source subsets were defined by file provenance because scanner metadata are missing for 106 cases. The source-transfer evaluation combines possible source effects with smaller training sets and different case composition, and alignment of the 22 header-aligned FLAIR cases was judged visually rather than measured. Results by lesion burden are descriptive, with small subgroups, and were not modelled jointly with network and input. All cases in ISLES’22 are confirmed infarcts, so robustness to infarct mimics, a known source of false positives for DWI models [18], was not assessed. The budget experiment covered one fold and one seed, and the follow-up runs used a later PyTorch version. Finally, the data were accessed through a public Kaggle copy of the official release.

Future work should test these findings on external datasets and against nnU-Net, repeat the comparisons with several seeds, and model the joint effects of network, input and lesion burden.

## 5. Conclusion

Under a shared preprocessing, training and evaluation framework on the ISLES’22 training data, a 3D DynUNet segmented acute-to-subacute ischemic stroke lesions more accurately than a 2D DynUNet at every input representation, with the clearest advantage in lesion detection and fewer false positives; descriptively, the advantage was largest for small lesions. Adding FLAIR, exponential ADC or an estimated b0 image to DWI and ADC gave no significant improvement for the 3D network. These results suggest that, for thick-slice clinical DWI, a suitably configured 3D network may matter more than the choice among these diffusion input representations, and that lesion-wise detection metrics and burden-stratified reporting should accompany Dice when segmentation methods are compared.

## Statements and Declarations

**Funding.** This research received no specific grant from any funding agency in the public, commercial, or not-for-profit sectors.

**Competing Interests.** The authors have no relevant financial or non-financial interests to disclose.

**Author Contributions.** Aderoju Abiola Mayokun: conceptualization, methodology, software, formal analysis, investigation, data curation, visualization and writing – original draft preparation. Ekundayo Hunsipe: data curation, software, investigation, validation and writing – review and editing. Ajose Tomilola: data curation, investigation, validation and writing – review and editing. Odim Mba: supervision, conceptualization, methodology, validation and writing – review and editing. All authors read and approved the final manuscript.

**Ethics Approval.** Not applicable. This retrospective study used only publicly available, de-identified MRI data released by the ISLES’22 challenge organisers [4]. No new data were collected from human participants.

**Consent to Participate.** Not applicable. No participants were recruited for this study; the data were collected and de-identified by the ISLES’22 organisers.

**Consent to Publish.** Not applicable. The article contains no identifiable individual data; the MRI images shown are de-identified and skull-stripped.

**Data Availability.** The ISLES’22 training data analysed in this study are publicly available. They were accessed through a public Kaggle copy of the dataset (orvile/isles-2022-brain-stoke-dataset), which mirrors the official release on Zenodo (https://zenodo.org/record/7153326).

**Permission to Reproduce Material from Other Sources.** The MRI images shown in the figures are from the publicly available ISLES'22 training dataset [4]. We obtained them through a public Kaggle copy (orvile/isles-2022-brain-stoke-dataset) that mirrors the official release (https://zenodo.org/record/7153326), and we used them in accordance with the dataset's terms of use. No other material from third-party sources is reproduced

**Use of Generative AI.** The authors used Claude (Anthropic) as an AI-assisted tool during the preparation of this manuscript (see Section 2.9). All AI-generated suggestions were reviewed and critically evaluated by the authors, who take full responsibility for the content, accuracy and integrity of the final manuscript.

# Supporting Information

## Two-Dimensional versus Three-Dimensional U-Net for Ischemic Stroke Lesion Segmentation: Effects of Diffusion Input and Lesion Size

Aderoju Abiola Mayokun, Ekundayo Hunsipe, Ajose Tomilola, Odim Mba

**Table S1.** Source naming styles of the DWI and ADC files in the Kaggle copy.

| Family | Style | Example inner DWI file name | Cases |
|---|---|---|---|
| A | strokeperf | sub-strokeperf0041_ses-20180528_ornt-2iso_skull-stripped_sequ-307_dwi.nii | 72 |
| A | basilarstroke | sub-basilarstroke0056_ses-20190915_ornt-2iso_skull-stripped_sequ-303_dwi.nii | 70 |
| A | ctsr | sub-ctsr01426_ses-20180514_ornt-2iso_skull-stripped_sequ-307_dwi.nii | 2 |
| B | Stroke (iso) | sub-Stroke72_iso_dwi_skull_stripped.nii | 54 |
| B | plain | dwi_skull-stripped.nii | 52 |

**Table S2.** Validation results of the 40 training runs (mean ± SD over five folds).

| Network | Input | Validation Dice | Lesion-wise F1 | Mean epochs trained | Early stops | Training time per run |
|---|---|---|---|---|---|---|
| 3D U-Net | dwi_adc | 0.759 ± 0.045 | 0.698 ± 0.038 | 184 | 2 of 5 | 0.61 h |
| 3D U-Net | dwi_adc_flair | 0.772 ± 0.043 | 0.703 ± 0.027 | 190 | 2 of 5 | 0.64 h |
| 3D U-Net | dwi_eadc | 0.759 ± 0.061 | 0.701 ± 0.029 | 180 | 3 of 5 | 0.61 h |
| 3D U-Net | dwi_adc_b0 | 0.763 ± 0.052 | 0.693 ± 0.034 | 196 | 1 of 5 | 0.67 h |
| 2D U-Net | dwi_adc | 0.696 ± 0.043 | 0.518 ± 0.022 | 170 | 4 of 5 | 0.38 h |
| 2D U-Net | dwi_adc_flair | 0.684 ± 0.035 | 0.517 ± 0.056 | 168 | 4 of 5 | 0.38 h |
| 2D U-Net | dwi_eadc | 0.683 ± 0.048 | 0.510 ± 0.023 | 178 | 2 of 5 | 0.40 h |
| 2D U-Net | dwi_adc_b0 | 0.691 ± 0.071 | 0.500 ± 0.047 | 178 | 3 of 5 | 0.41 h |

*Scores are from each run’s best checkpoint on its 40 validation cases.*

**Table S3.** Validation Dice per fold.

| Network | Input | Fold 0 | Fold 1 | Fold 2 | Fold 3 | Fold 4 |
|---|---|---|---|---|---|---|
| 3D U-Net | dwi_adc | 0.784 | 0.804 | 0.787 | 0.707 | 0.714 |
| 3D U-Net | dwi_adc_flair | 0.790 | 0.818 | 0.781 | 0.701 | 0.771 |
| 3D U-Net | dwi_eadc | 0.766 | 0.829 | 0.790 | 0.665 | 0.742 |
| 3D U-Net | dwi_adc_b0 | 0.794 | 0.818 | 0.781 | 0.688 | 0.735 |
| 2D U-Net | dwi_adc | 0.719 | 0.747 | 0.714 | 0.646 | 0.655 |
| 2D U-Net | dwi_adc_flair | 0.696 | 0.731 | 0.694 | 0.648 | 0.650 |
| 2D U-Net | dwi_eadc | 0.642 | 0.748 | 0.720 | 0.656 | 0.650 |
| 2D U-Net | dwi_adc_b0 | 0.712 | 0.774 | 0.727 | 0.589 | 0.655 |

**Table S4.** Development-set results by source subset (out-of-fold, cases with a lesion).

| Network | Input | Dice, subset A (n = 117) | Dice, subset B (n = 80) | F1, subset A | F1, subset B |
|---|---|---|---|---|---|
| 3D U-Net | dwi_adc | 0.720 | 0.808 | 0.689 | 0.701 |
| 3D U-Net | dwi_adc_flair | 0.740 | 0.810 | 0.683 | 0.720 |
| 3D U-Net | dwi_eadc | 0.728 | 0.807 | 0.695 | 0.710 |
| 3D U-Net | dwi_adc_b0 | 0.732 | 0.813 | 0.679 | 0.715 |
| 2D U-Net | dwi_adc | 0.683 | 0.741 | 0.567 | 0.467 |

| Network | Input | Dice, subset A (n = 117) | Dice, subset B (n = 80) | F1, subset A | F1, subset B |
|---|---|---|---|---|---|
| 2D U-Net | dwi_adc_flair | 0.678 | 0.719 | 0.560 | 0.473 |
| 2D U-Net | dwi_eadc | 0.677 | 0.718 | 0.552 | 0.467 |
| 2D U-Net | dwi_adc_b0 | 0.669 | 0.750 | 0.532 | 0.473 |

**Table S5.** Cases kept at header-based FLAIR alignment (n = 22).

| Case | Split | Source subset | Burden group | Mattes metric, before and after registration |
|---|---|---|---|---|
| sub-strokecase0009 | Development | A | 1 to 10 mL | −0.236 |
| sub-strokecase0011 | Test | A | 10 to 50 mL | −0.243 |
| sub-strokecase0030 | Development | A | Under 1 mL | −0.321 |
| sub-strokecase0045 | Development | A | Under 1 mL | −0.330 |
| sub-strokecase0052 | Development | A | 10 to 50 mL | −0.270 |
| sub-strokecase0077 | Development | A | 10 to 50 mL | −0.296 |
| sub-strokecase0087 | Test | A | 50 mL or more | −0.336 |
| sub-strokecase0130 | Development | A | 1 to 10 mL | −0.295 |
| sub-strokecase0143 | Development | A | 1 to 10 mL | −0.320 |
| sub-strokecase0153 | Development | B | 10 to 50 mL | −0.396 |
| sub-strokecase0157 | Development | A | 1 to 10 mL | −0.387 |
| sub-strokecase0167 | Development | B | 1 to 10 mL | −0.483 |
| sub-strokecase0188 | Development | B | 10 to 50 mL | −0.549 |
| sub-strokecase0192 | Test | B | 10 to 50 mL | −0.464 |
| sub-strokecase0207 | Test | B | 10 to 50 mL | −0.395 |
| sub-strokecase0208 | Development | B | 10 to 50 mL | −0.502 |
| sub-strokecase0210 | Development | B | 10 to 50 mL | −0.347 |
| sub-strokecase0224 | Development | A | 10 to 50 mL | −0.419 |
| sub-strokecase0234 | Development | A | Under 1 mL | −0.348 |
| sub-strokecase0241 | Development | B | 1 to 10 mL | −0.329 |
| sub-strokecase0242 | Test | A | 1 to 10 mL | −0.318 |
| sub-strokecase0249 | Development | B | 10 to 50 mL | −0.439 |

*The Mattes mutual information metric (lower is better) was identical before and after registration in all 22 cases, so the registered result was not accepted.*

**Table S6.** Agreement between predicted and true lesion volume.

| Network | Input | Dev ICC | Dev bias (mL) | Dev limits of agreement (mL) | Test ICC | Test bias (mL) | Test limits of agreement (mL) |
|---|---|---|---|---|---|---|---|
| 3D U-Net | dwi_adc | 0.835 | −4.21 | −54.1 to 45.6 | 0.950 | −3.09 | −18.2 to 12.0 |
| 3D U-Net | dwi_adc_flair | 0.815 | −3.82 | −57.1 to 49.5 | 0.971 | −2.78 | −14.2 to 8.6 |
| 3D U-Net | dwi_eadc | 0.819 | −4.26 | −56.9 to 48.4 | 0.946 | −3.33 | −18.9 to 12.2 |
| 3D U-Net | dwi_adc_b0 | 0.842 | −3.39 | −52.7 to 45.9 | 0.963 | −2.62 | −16.0 to 10.7 |
| 2D U-Net | dwi_adc | 0.841 | −4.71 | −53.1 to 43.7 | 0.945 | −3.51 | −19.2 to 12.2 |
| 2D U-Net | dwi_adc_flair | 0.832 | −3.76 | −54.6 to 47.0 | 0.964 | −3.08 | −16.0 to 9.8 |
| 2D U-Net | dwi_eadc | 0.828 | −4.79 | −55.0 to 45.5 | 0.942 | −3.69 | −19.8 to 12.4 |
| 2D U-Net | dwi_adc_b0 | 0.865 | −3.93 | −49.2 to 41.4 | 0.944 | −3.33 | −19.2 to 12.6 |

*ICC(2,1), two-way, absolute agreement. Bias is predicted minus true volume. Dev: 197 development cases with a lesion; test: 50 locked test cases.*

**Table S7.** Source-transfer Dice / lesion-wise F1 by burden group (mean over cases).

| Train → test | Network | Under 1 mL | 1 to 10 mL | 10 to 50 mL | 50 mL or more |
| --- | --- | --- | --- | --- | --- |
| A → B | 3D U-Net | 0.681 / 0.617 | 0.747 / 0.547 | 0.775 / 0.630 | 0.884 / 0.739 |
| A → B | 2D U-Net | 0.546 / 0.354 | 0.744 / 0.596 | 0.789 / 0.531 | 0.870 / 0.533 |
| B → A | 3D U-Net | 0.267 / 0.472 | 0.641 / 0.745 | 0.797 / 0.662 | 0.684 / 0.568 |
| B → A | 2D U-Net | 0.248 / 0.403 | 0.600 / 0.559 | 0.779 / 0.539 | 0.692 / 0.487 |

*Values are Dice / lesion-wise F1. Group sizes are 22, 26, 28 and 4 cases for A → B, and 12, 50, 35 and 20 cases for B → A.*

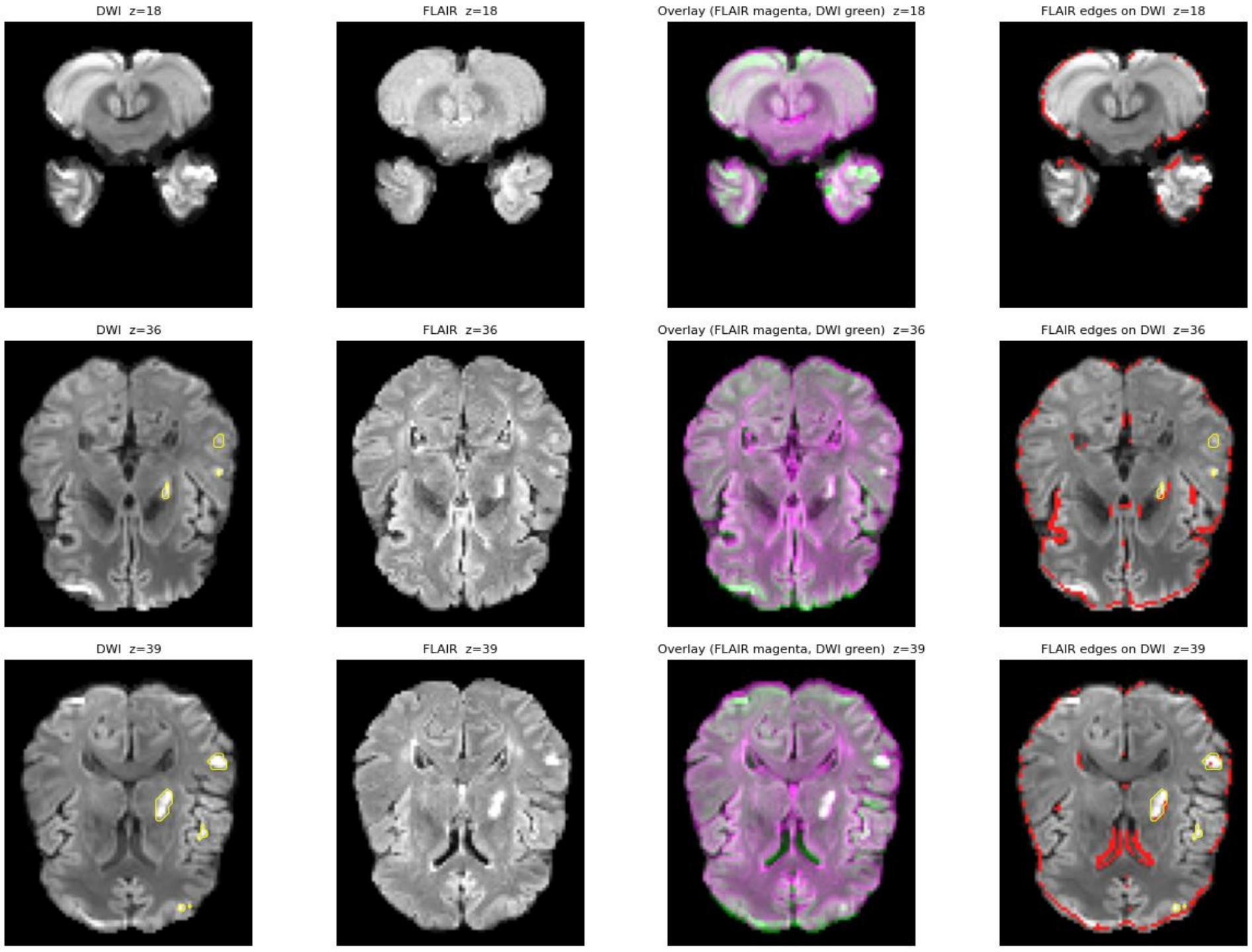

**Figure S1.** FLAIR alignment check for sub-strokecase0009 (development set, subset A), kept at header-based alignment. Rows show three axial slice levels. Columns show DWI with the expert lesion outline (yellow), resampled FLAIR, an overlay (FLAIR magenta, DWI green) and FLAIR edges (red) on DWI.

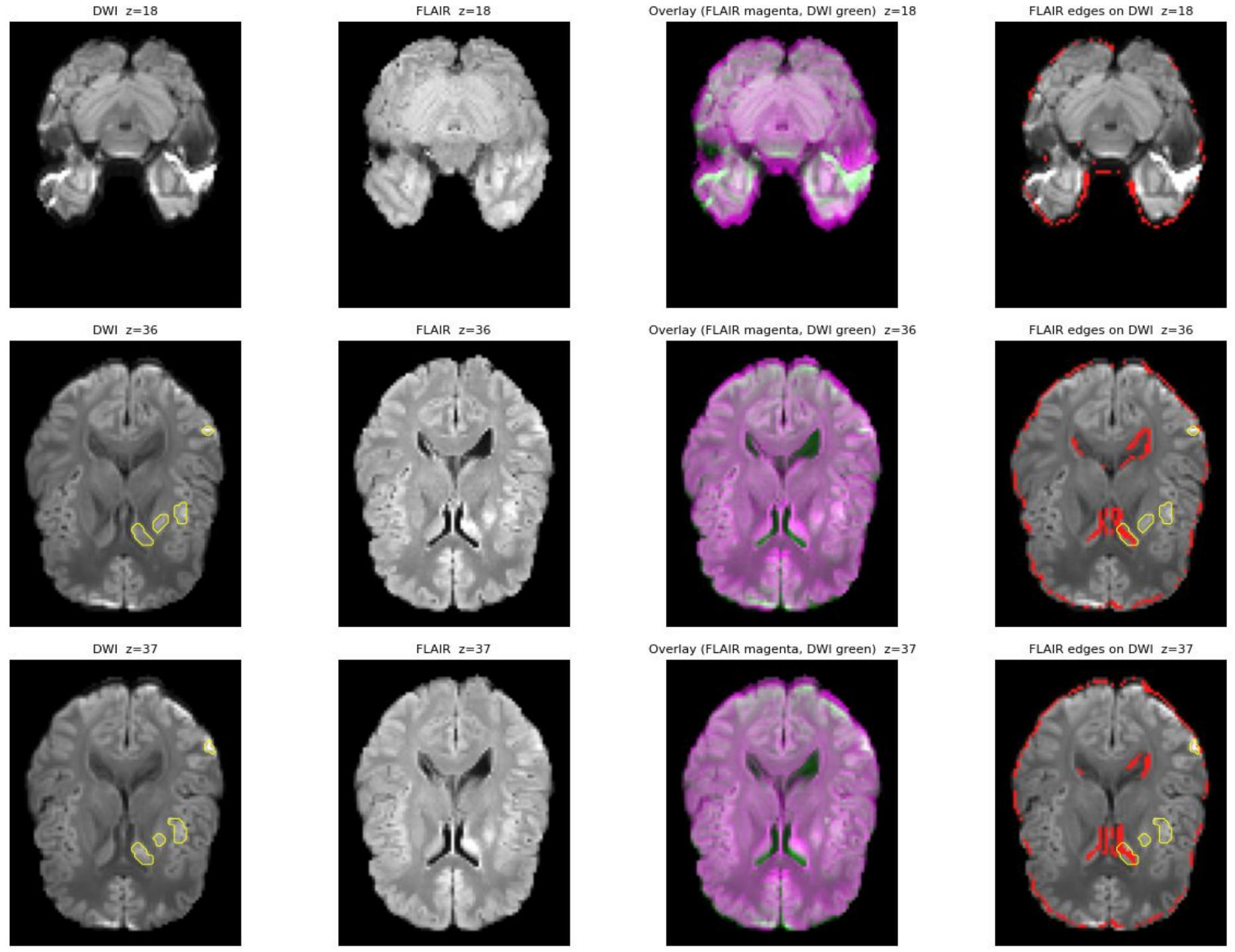

**Figure S2.** FLAIR alignment check for sub-strokecase0011 (test set, subset A), kept at header-based alignment. Rows show three axial slice levels. Columns show DWI with the expert lesion outline (yellow), resampled FLAIR, an overlay (FLAIR magenta, DWI green) and FLAIR edges (red) on DWI.

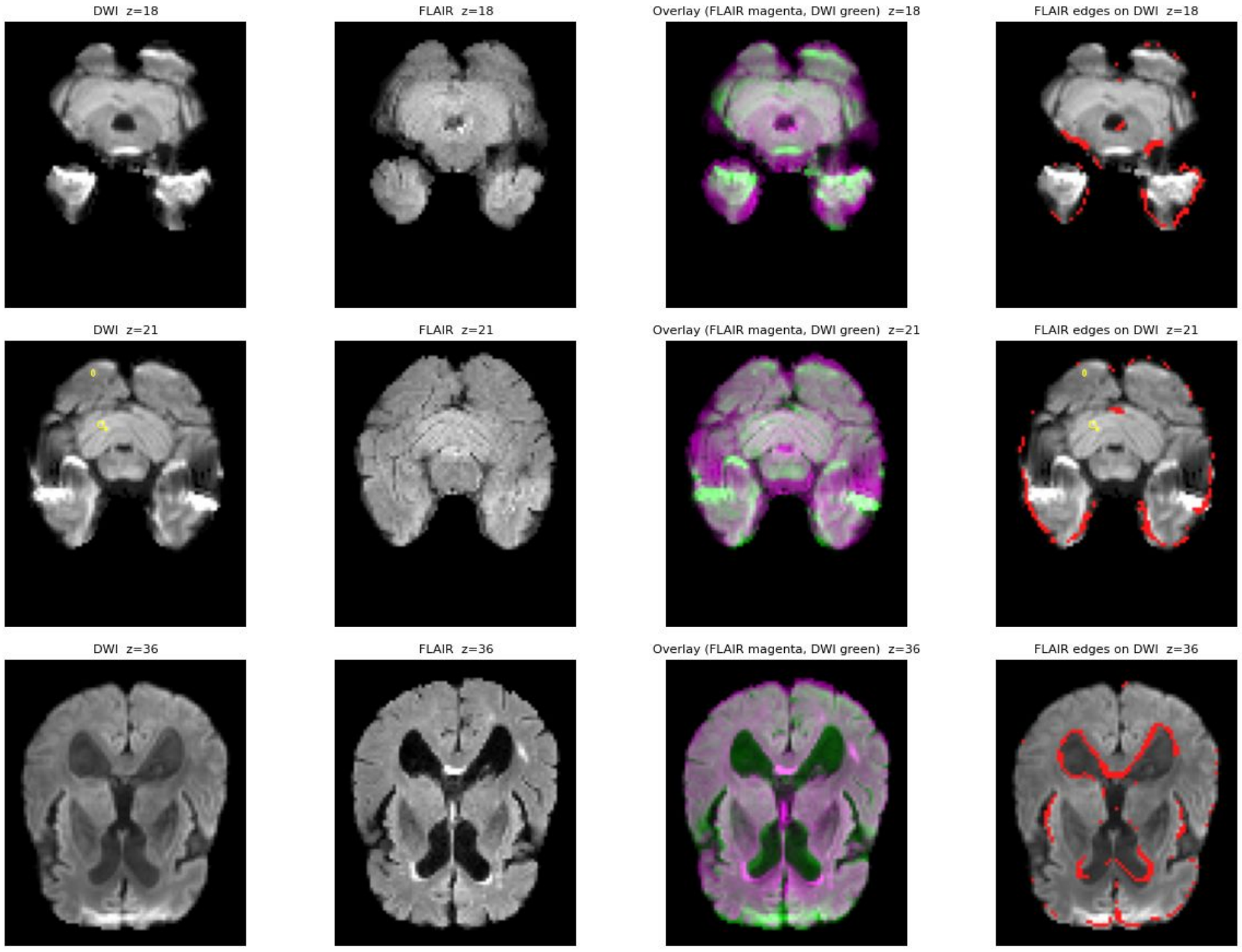

**Figure S3.** FLAIR alignment check for sub-strokecase0030 (development set, subset A), kept at header-based alignment. Rows show three axial slice levels. Columns show DWI with the expert lesion outline (yellow), resampled FLAIR, an overlay (FLAIR magenta, DWI green) and FLAIR edges (red) on DWI.

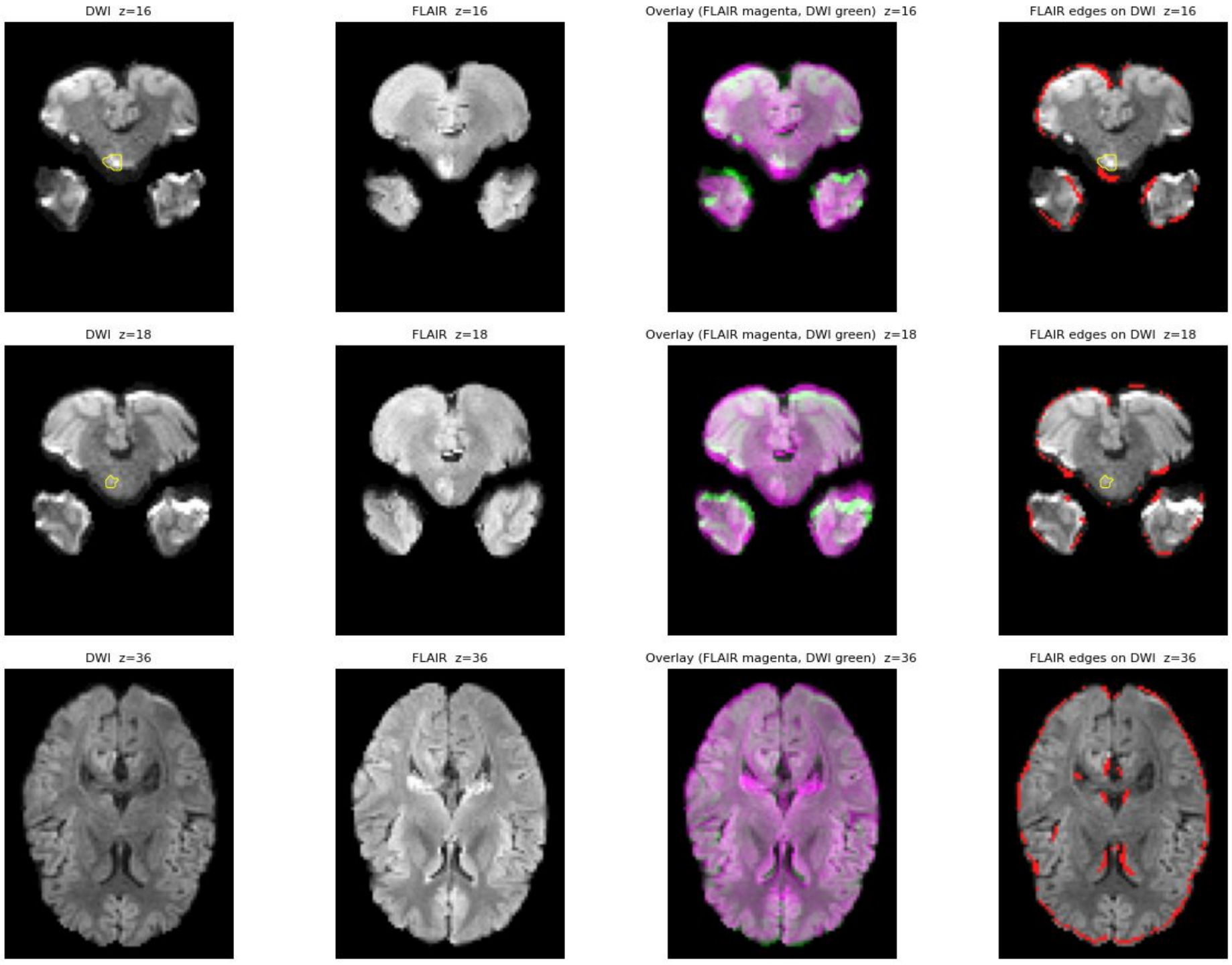

**Figure S4.** FLAIR alignment check for sub-strokecase0045 (development set, subset A), kept at header-based alignment. Rows show three axial slice levels. Columns show DWI with the expert lesion outline (yellow), resampled FLAIR, an overlay (FLAIR magenta, DWI green) and FLAIR edges (red) on DWI.

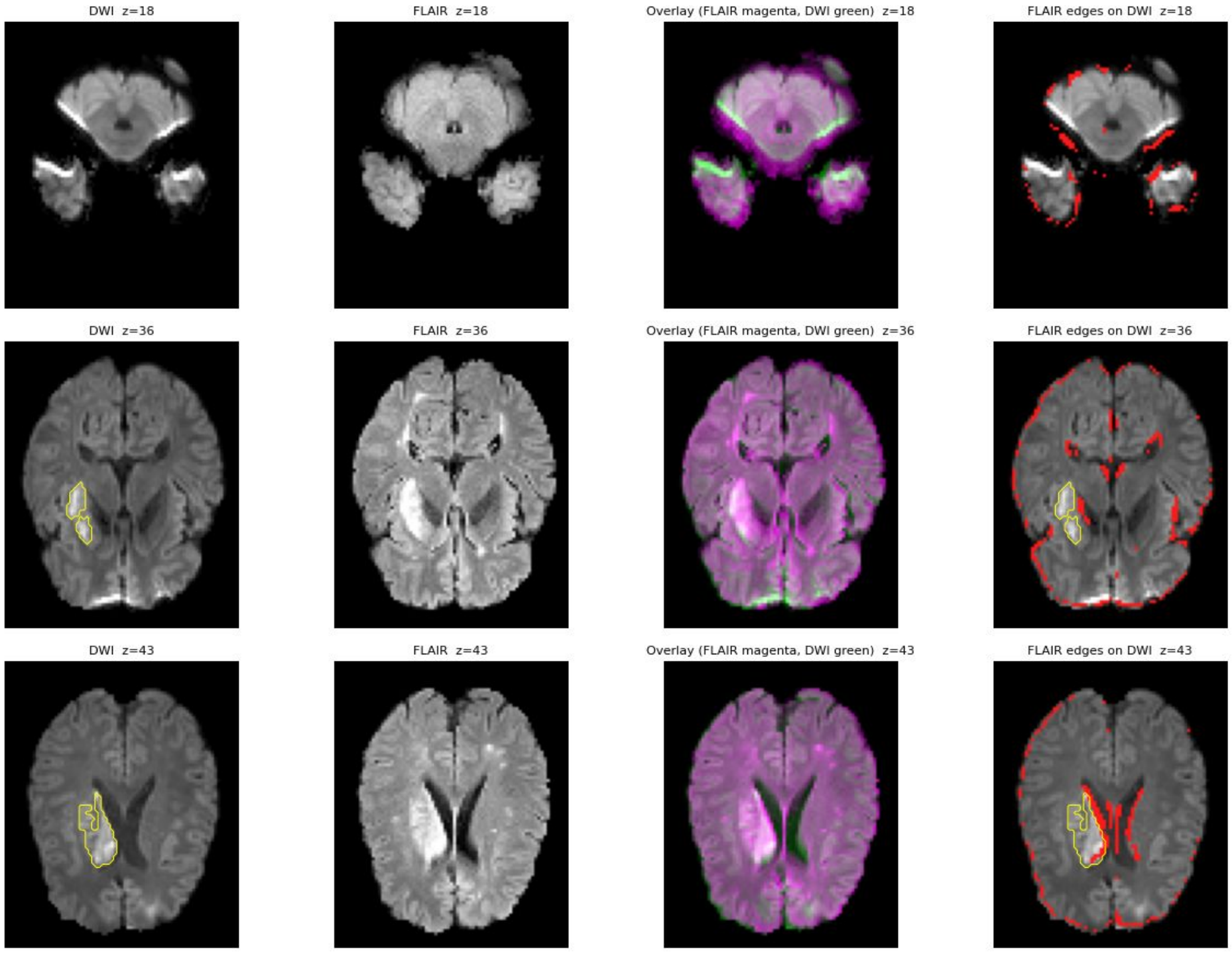

**Figure S5.** FLAIR alignment check for sub-strokecase0052 (development set, subset A), kept at header-based alignment. Rows show three axial slice levels. Columns show DWI with the expert lesion outline (yellow), resampled FLAIR, an overlay (FLAIR magenta, DWI green) and FLAIR edges (red) on DWI.

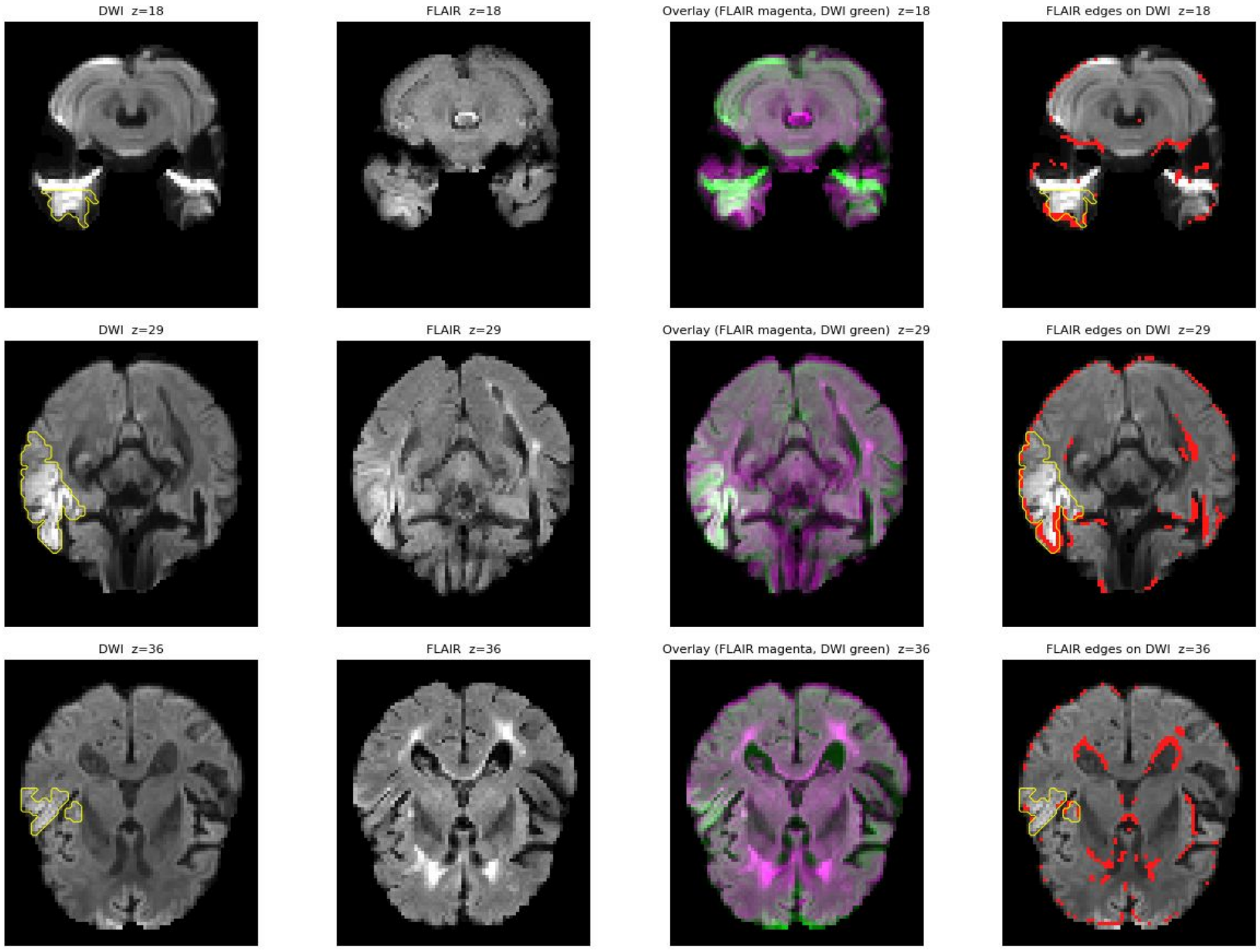

**Figure S6.** FLAIR alignment check for sub-strokecase0077 (development set, subset A), kept at header-based alignment. Rows show three axial slice levels. Columns show DWI with the expert lesion outline (yellow), resampled FLAIR, an overlay (FLAIR magenta, DWI green) and FLAIR edges (red) on DWI.

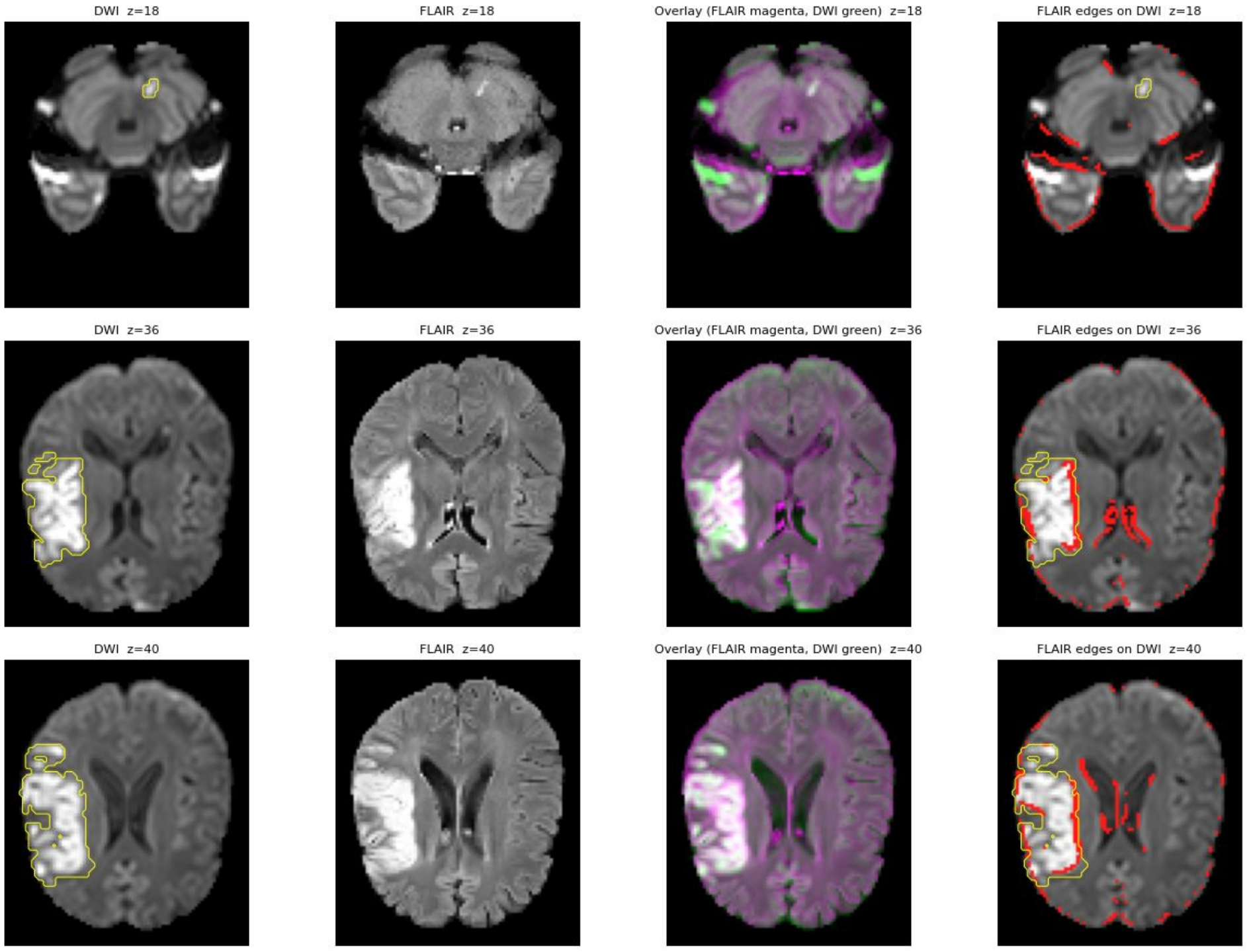

**Figure S7.** FLAIR alignment check for sub-strokecase0087 (test set, subset A), kept at header-based alignment. Rows show three axial slice levels. Columns show DWI with the expert lesion outline (yellow), resampled FLAIR, an overlay (FLAIR magenta, DWI green) and FLAIR edges (red) on DWI.

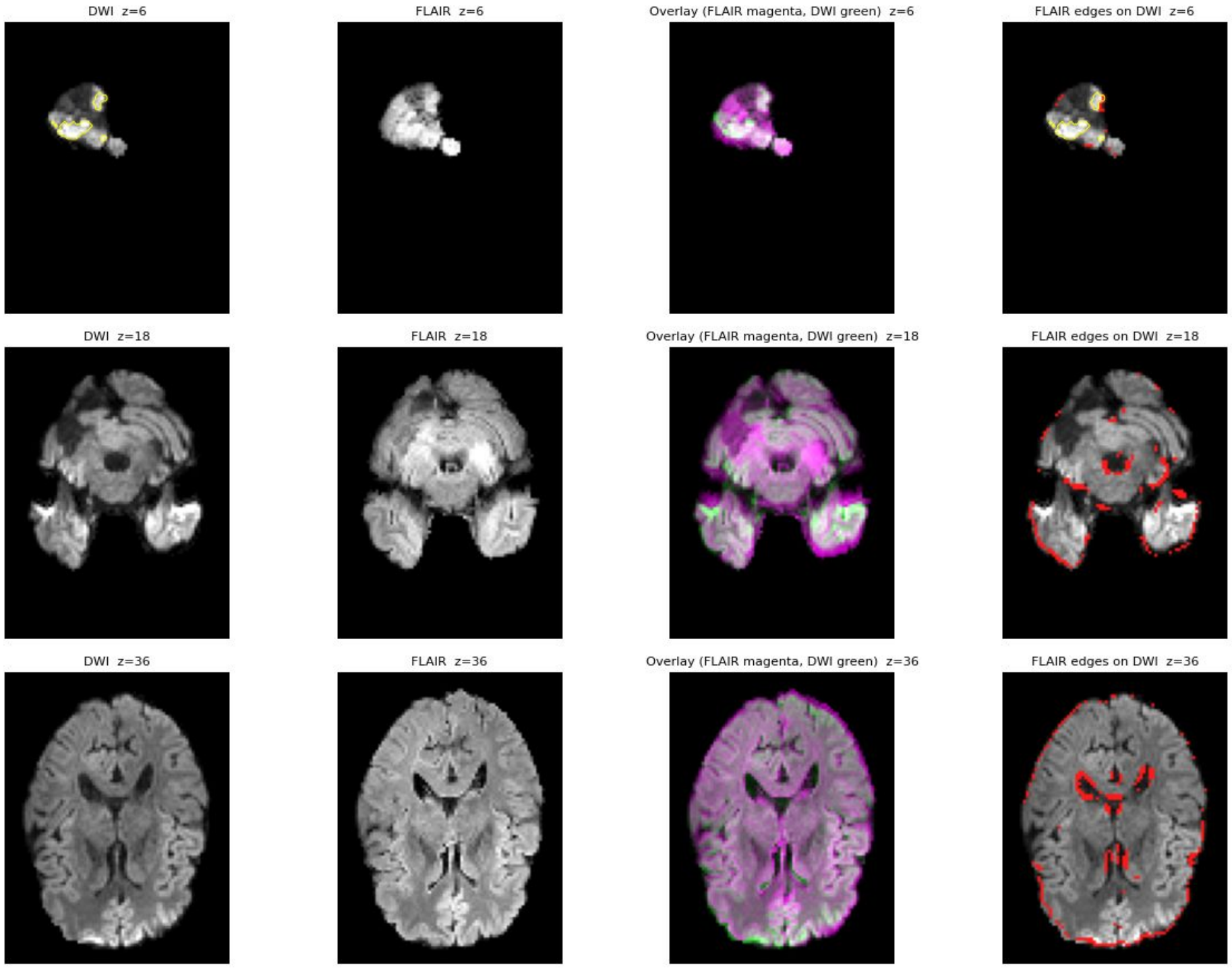

**Figure S8.** FLAIR alignment check for sub-strokecase0130 (development set, subset A), kept at header-based alignment. Rows show three axial slice levels. Columns show DWI with the expert lesion outline (yellow), resampled FLAIR, an overlay (FLAIR magenta, DWI green) and FLAIR edges (red) on DWI.

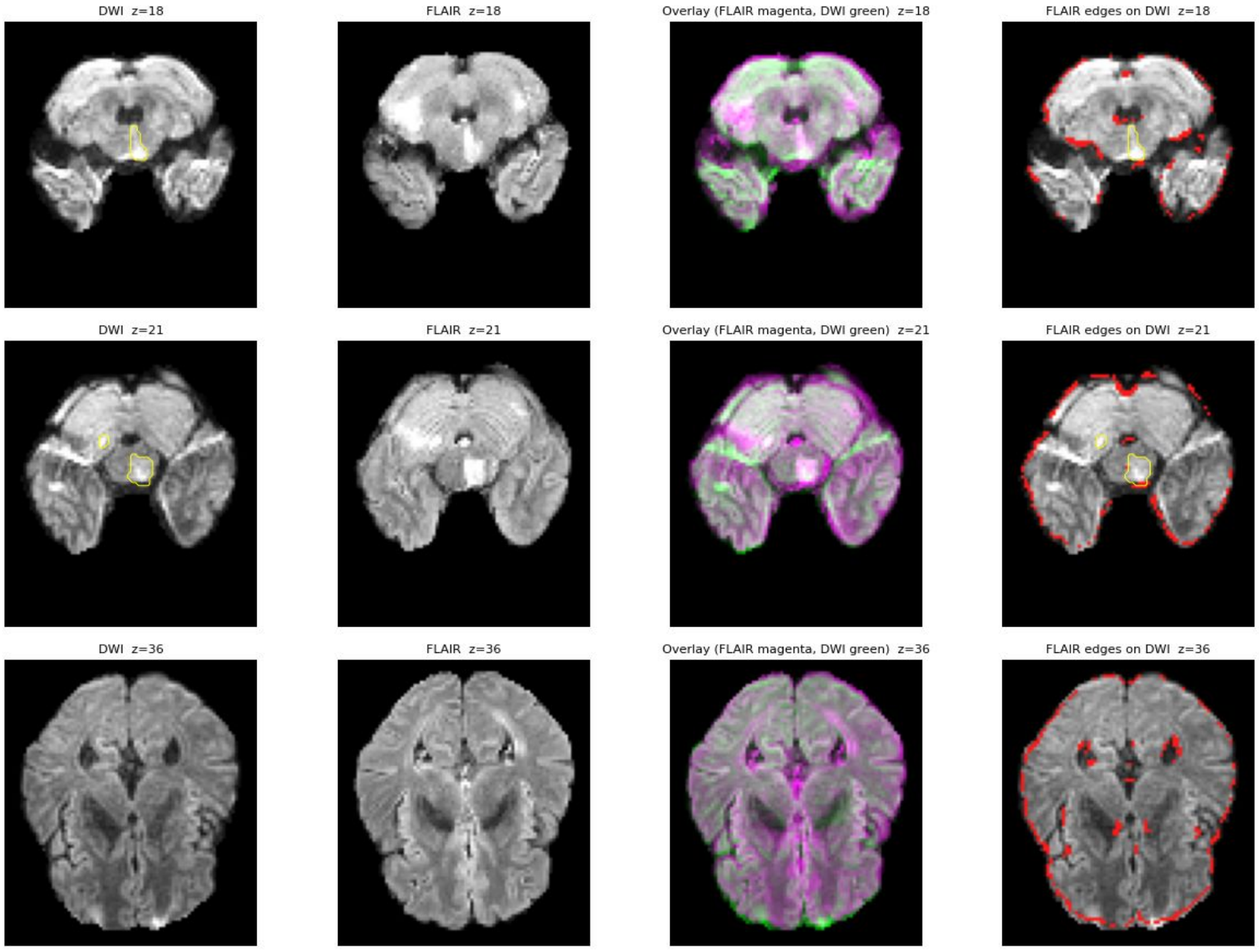

**Figure S9.** FLAIR alignment check for sub-strokecase0143 (development set, subset A), kept at header-based alignment. Rows show three axial slice levels. Columns show DWI with the expert lesion outline (yellow), resampled FLAIR, an overlay (FLAIR magenta, DWI green) and FLAIR edges (red) on DWI.

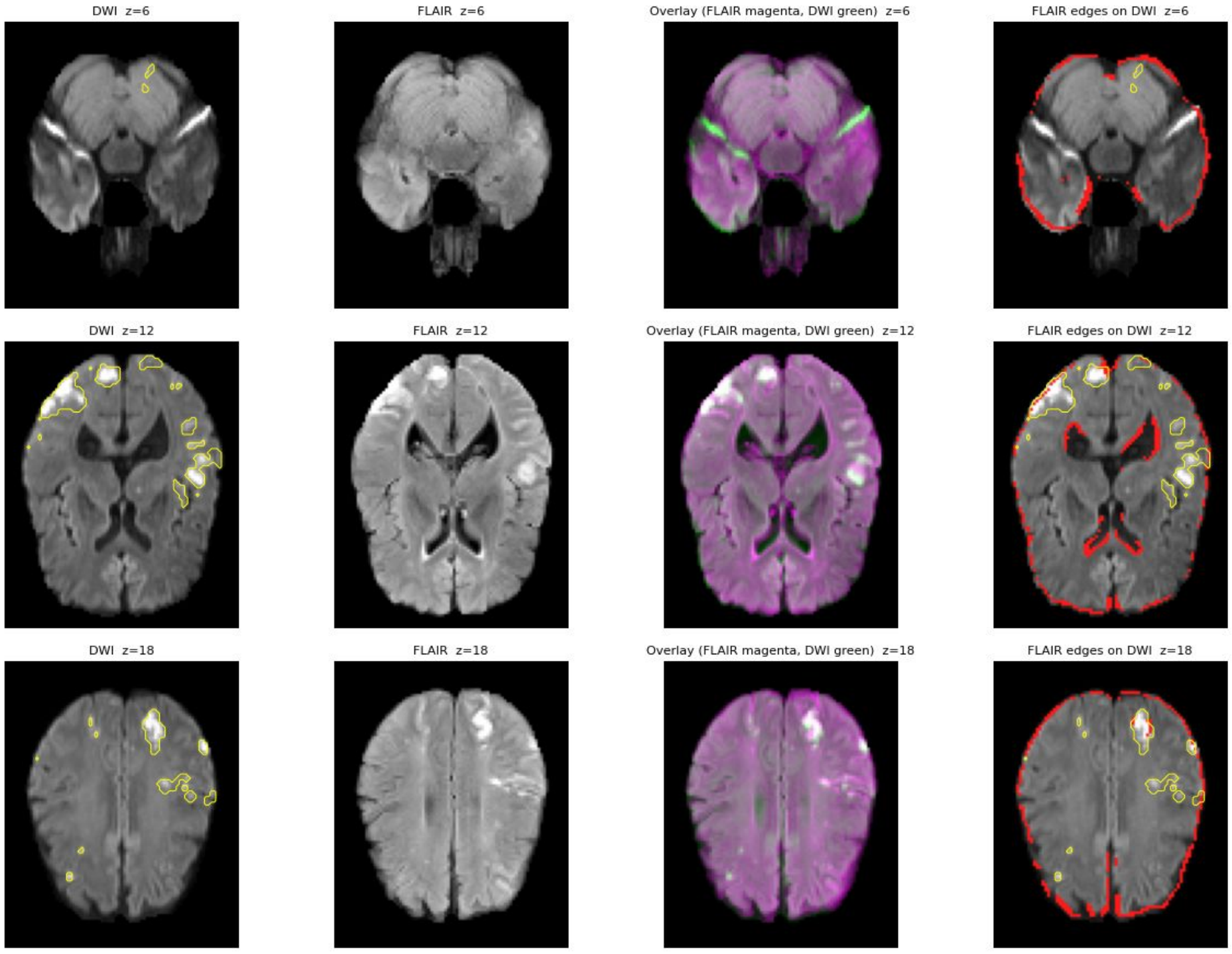

**Figure S10.** FLAIR alignment check for sub-strokecase0153 (development set, subset B), kept at header-based alignment. Rows show three axial slice levels. Columns show DWI with the expert lesion outline (yellow), resampled FLAIR, an overlay (FLAIR magenta, DWI green) and FLAIR edges (red) on DWI.

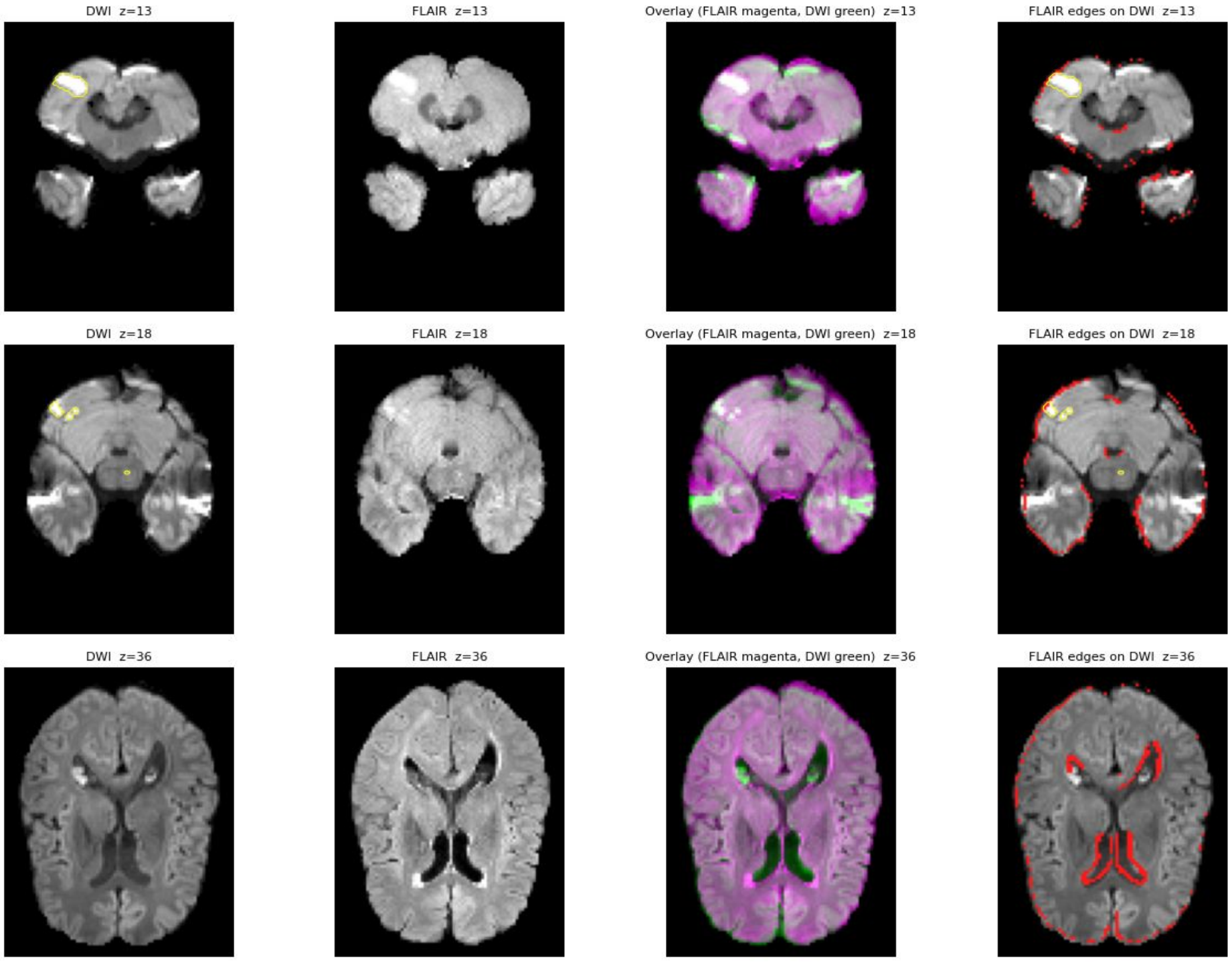

**Figure S11.** FLAIR alignment check for sub-strokecase0157 (development set, subset A), kept at header-based alignment. Rows show three axial slice levels. Columns show DWI with the expert lesion outline (yellow), resampled FLAIR, an overlay (FLAIR magenta, DWI green) and FLAIR edges (red) on DWI.

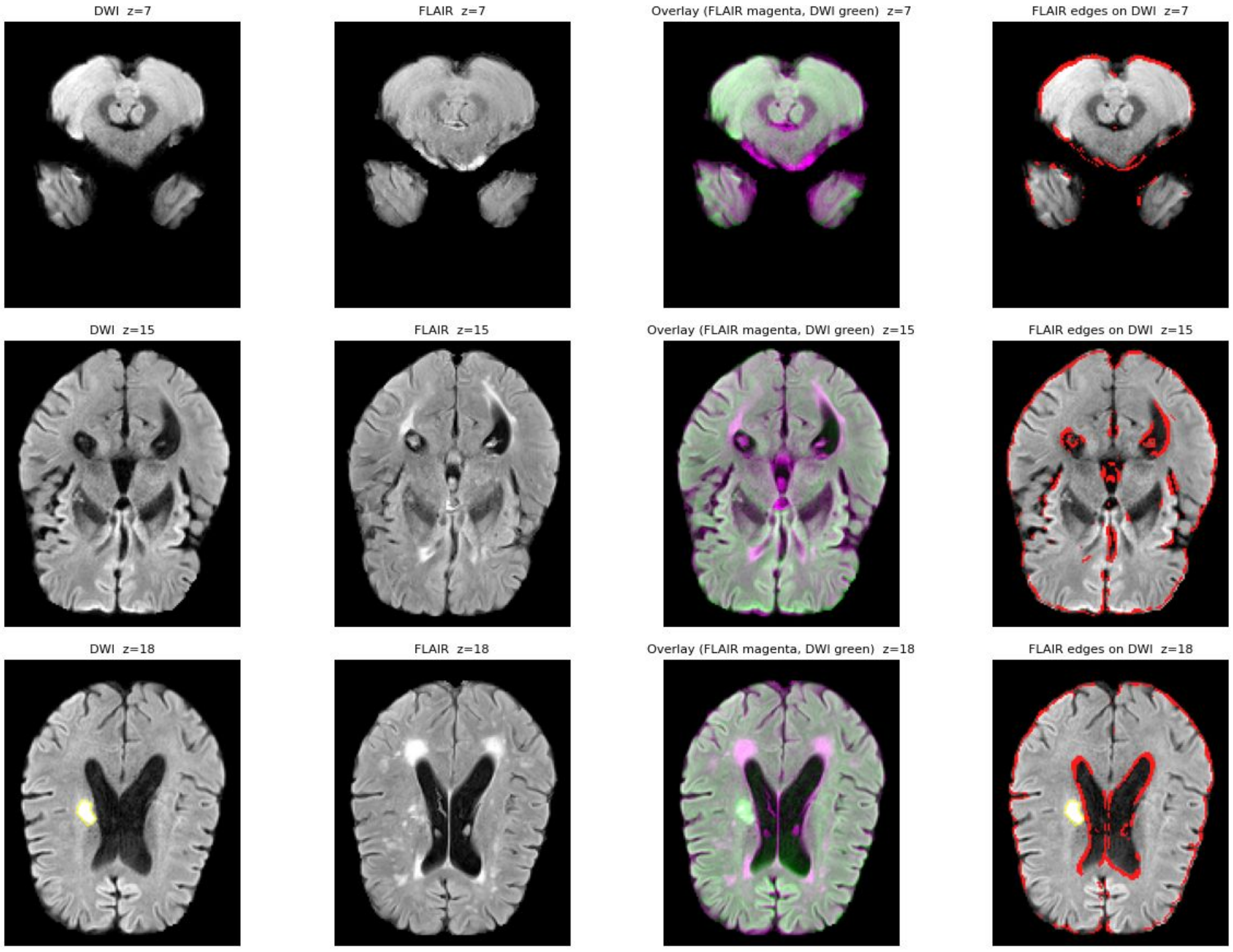

**Figure S12.** FLAIR alignment check for sub-strokecase0167 (development set, subset B), kept at header-based alignment. Rows show three axial slice levels. Columns show DWI with the expert lesion outline (yellow), resampled FLAIR, an overlay (FLAIR magenta, DWI green) and FLAIR edges (red) on DWI.

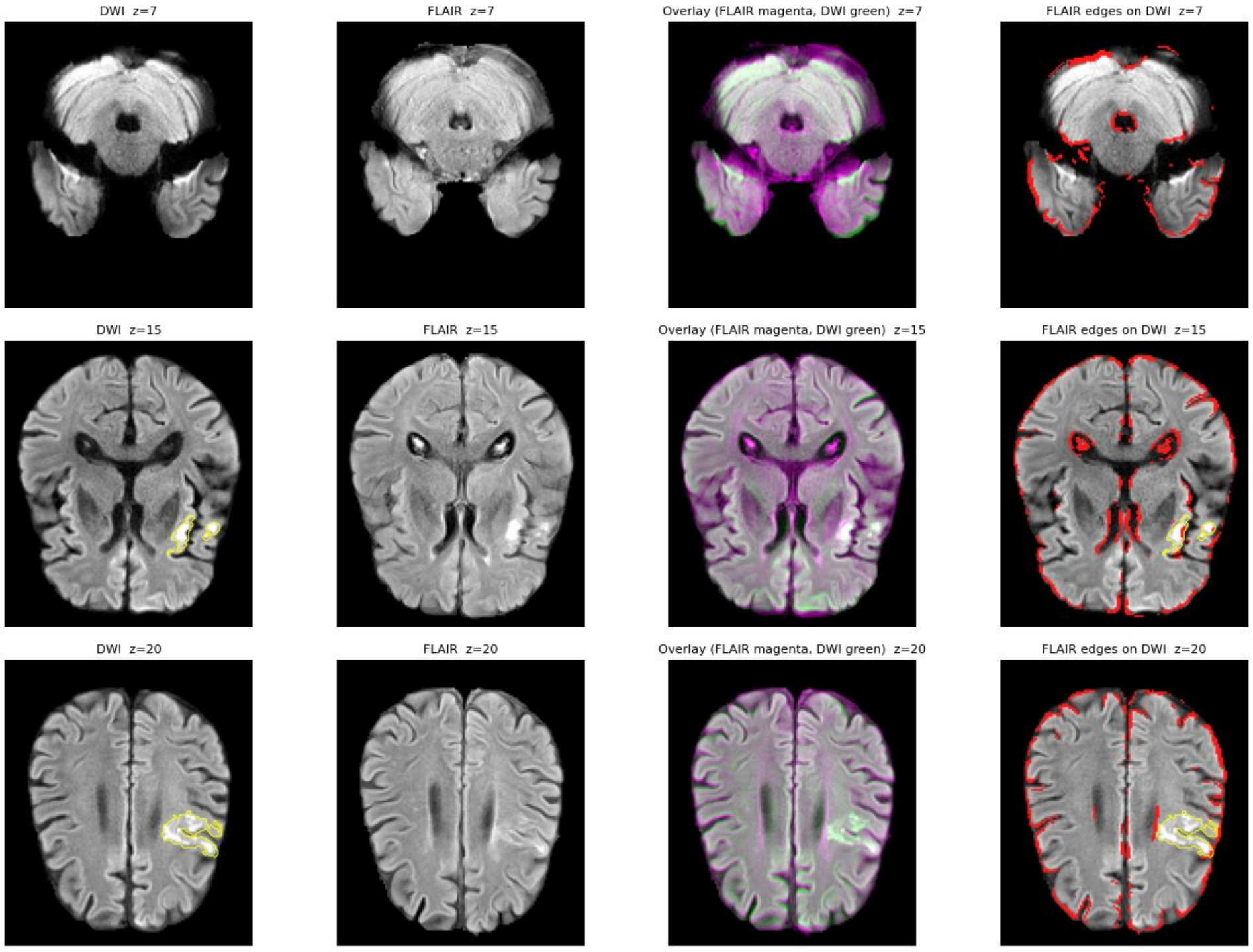

**Figure S13.** FLAIR alignment check for sub-strokecase0188 (development set, subset B), kept at header-based alignment. Rows show three axial slice levels. Columns show DWI with the expert lesion outline (yellow), resampled FLAIR, an overlay (FLAIR magenta, DWI green) and FLAIR edges (red) on DWI.

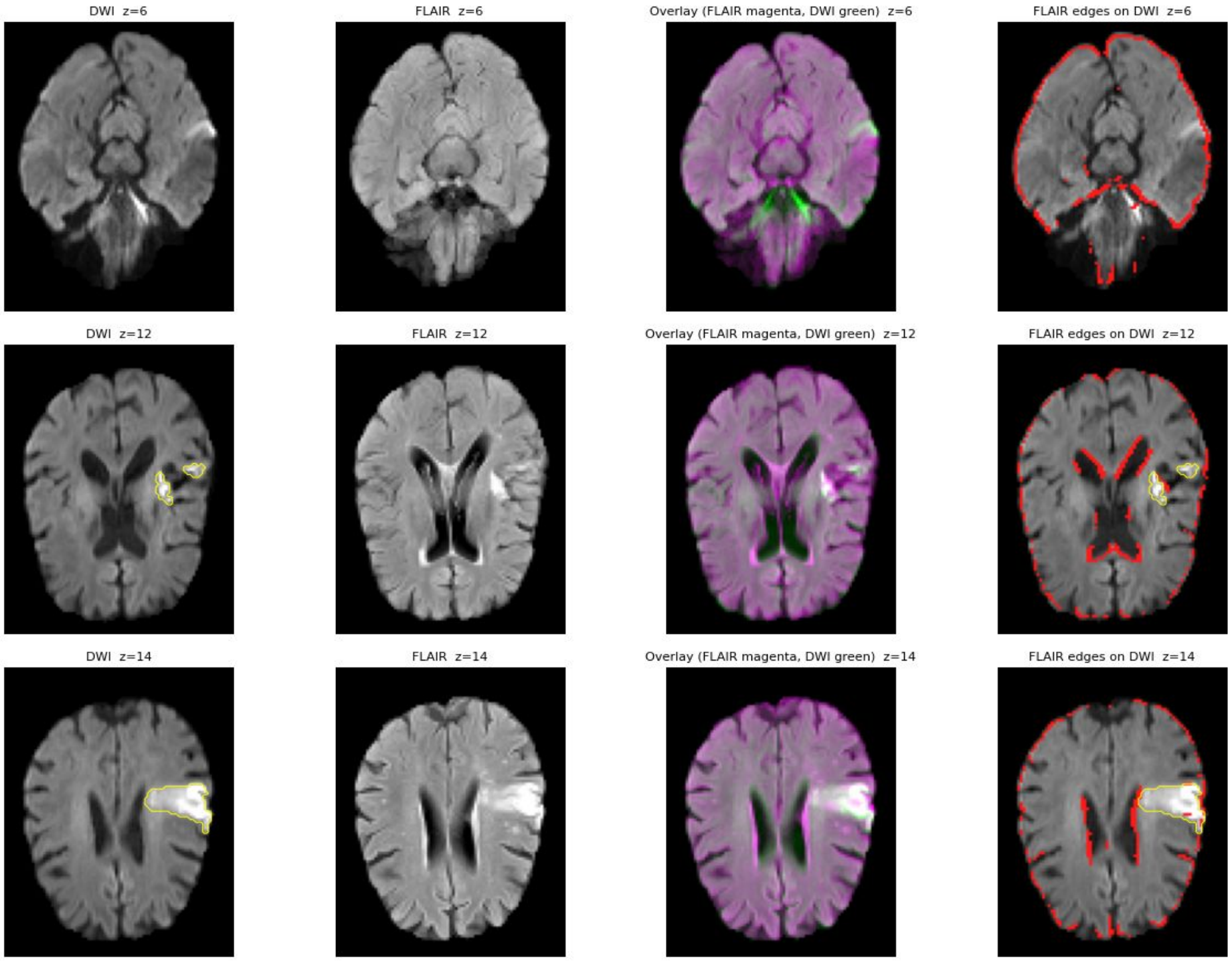

**Figure S14.** FLAIR alignment check for sub-strokecase0192 (test set, subset B), kept at header-based alignment. Rows show three axial slice levels. Columns show DWI with the expert lesion outline (yellow), resampled FLAIR, an overlay (FLAIR magenta, DWI green) and FLAIR edges (red) on DWI.

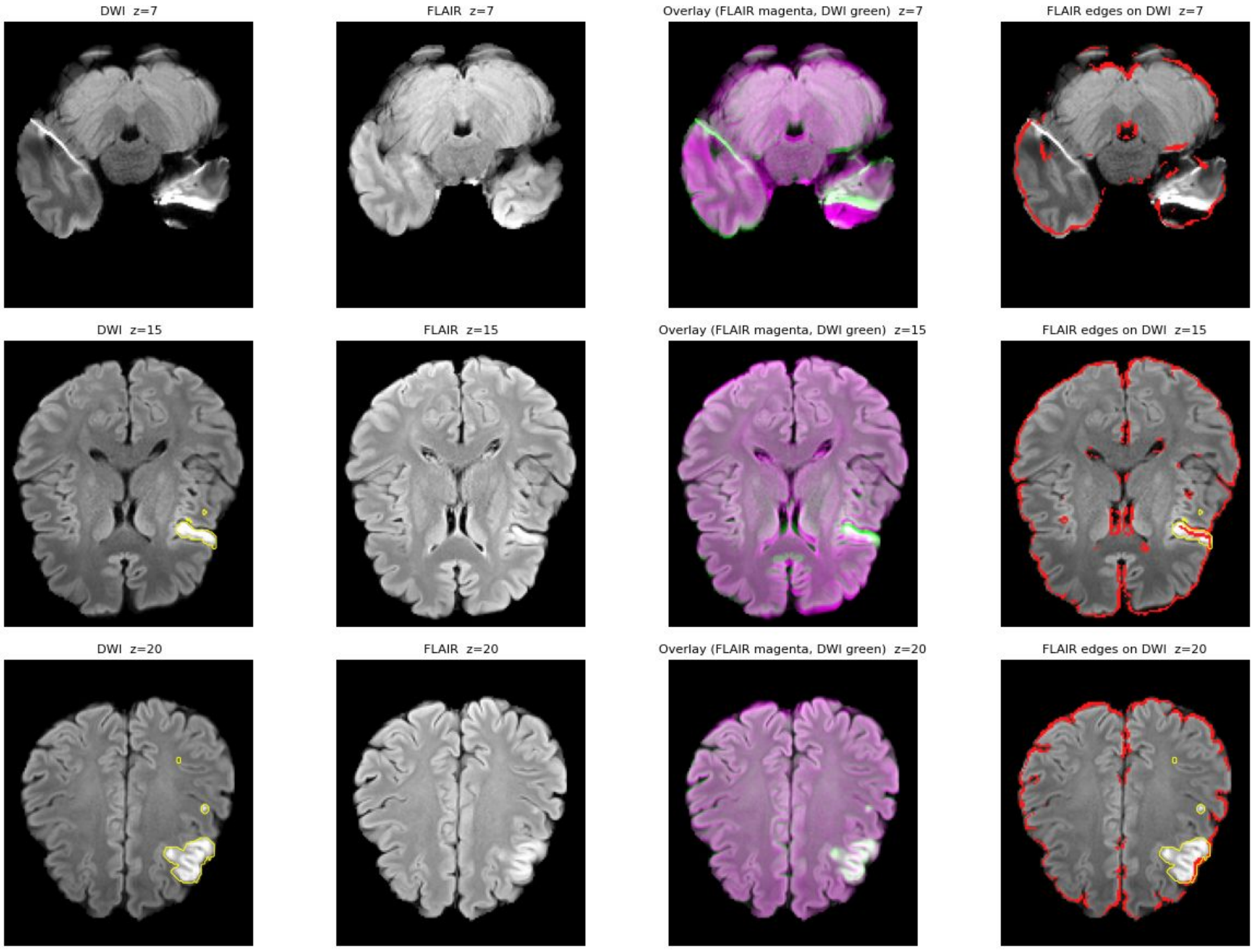

**Figure S15.** FLAIR alignment check for sub-strokecase0207 (test set, subset B), kept at header-based alignment. Rows show three axial slice levels. Columns show DWI with the expert lesion outline (yellow), resampled FLAIR, an overlay (FLAIR magenta, DWI green) and FLAIR edges (red) on DWI.

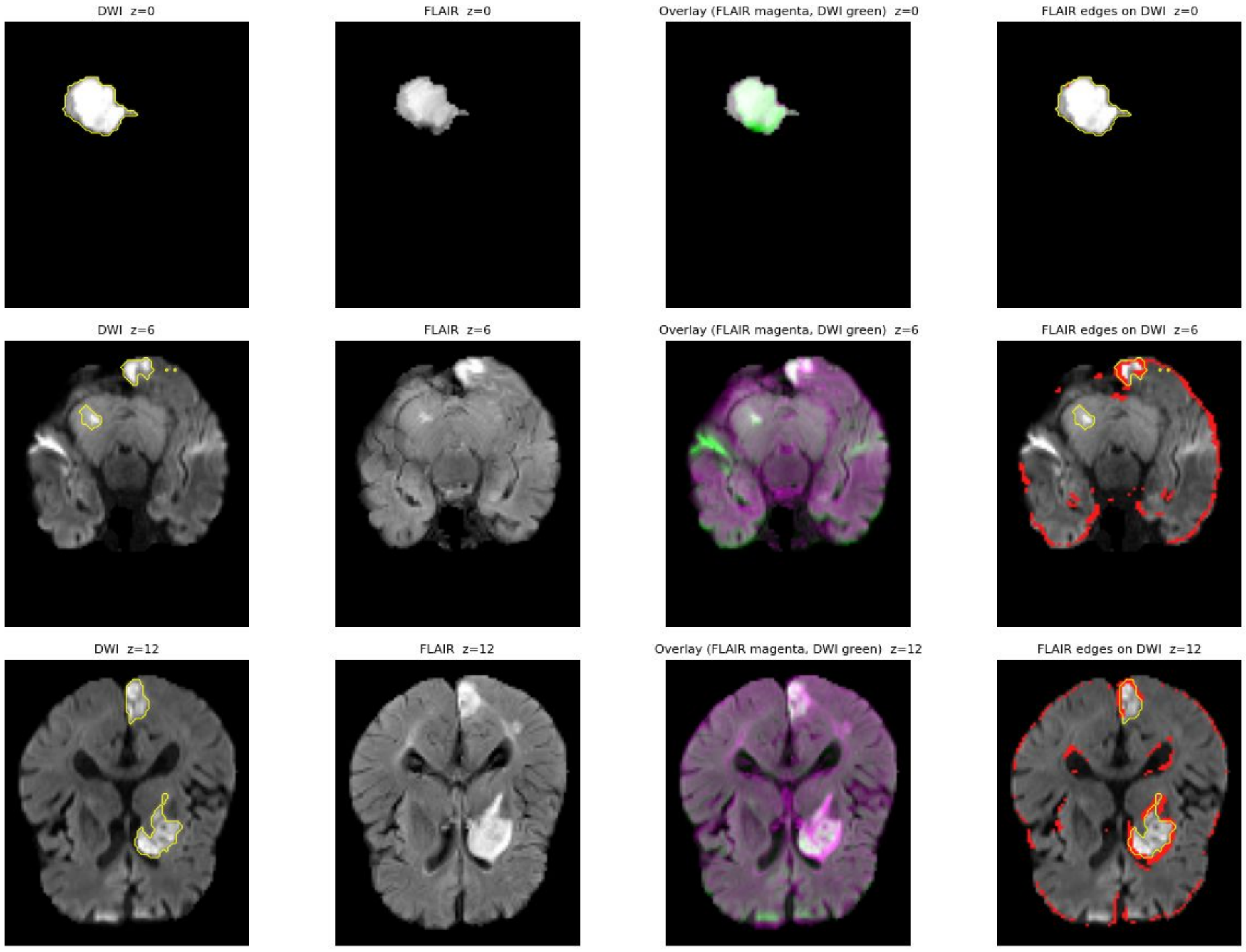

**Figure S16.** FLAIR alignment check for sub-strokecase0208 (development set, subset B), kept at header-based alignment. Rows show three axial slice levels. Columns show DWI with the expert lesion outline (yellow), resampled FLAIR, an overlay (FLAIR magenta, DWI green) and FLAIR edges (red) on DWI.

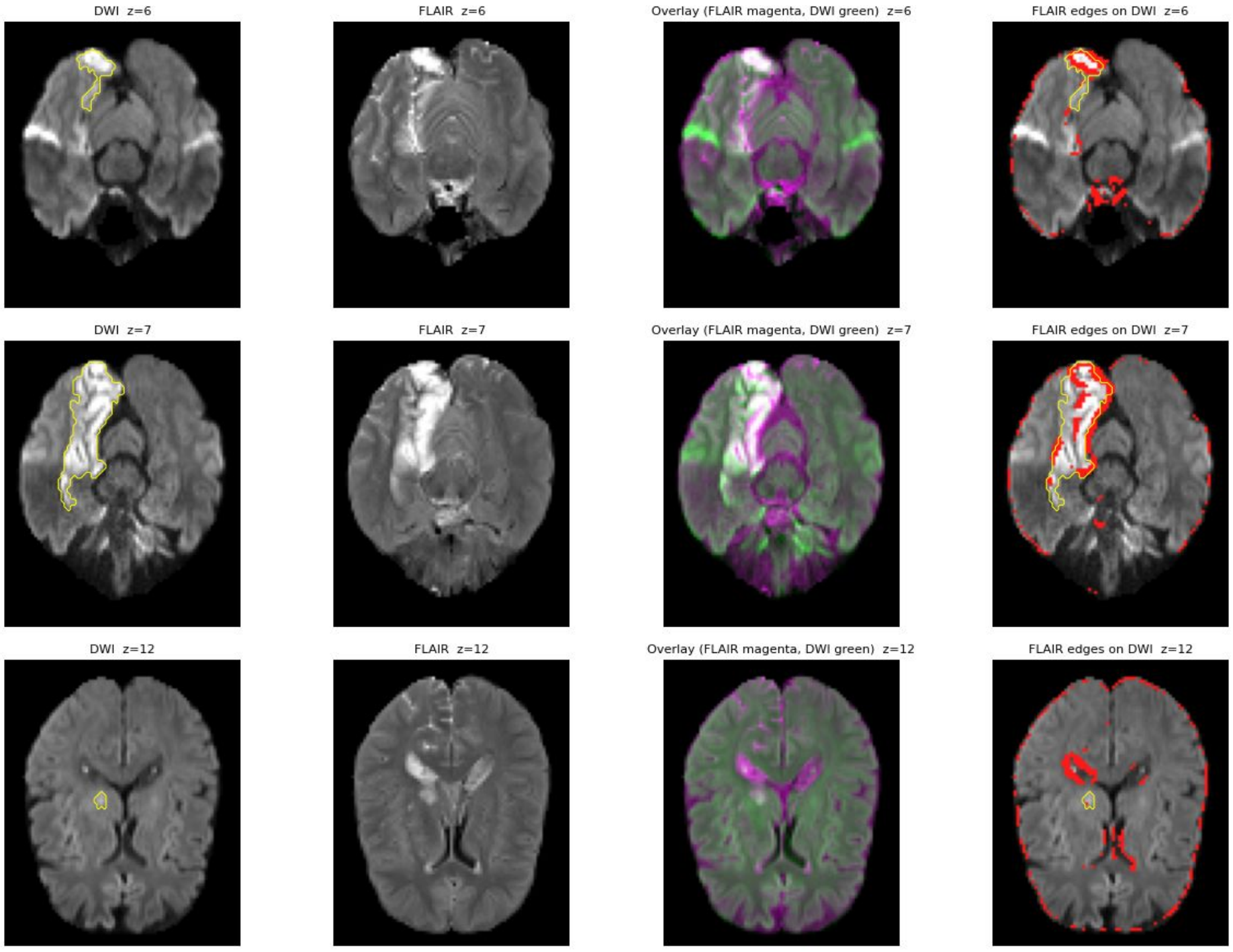

**Figure S17.** FLAIR alignment check for sub-strokecase0210 (development set, subset B), kept at header-based alignment. Rows show three axial slice levels. Columns show DWI with the expert lesion outline (yellow), resampled FLAIR, an overlay (FLAIR magenta, DWI green) and FLAIR edges (red) on DWI.

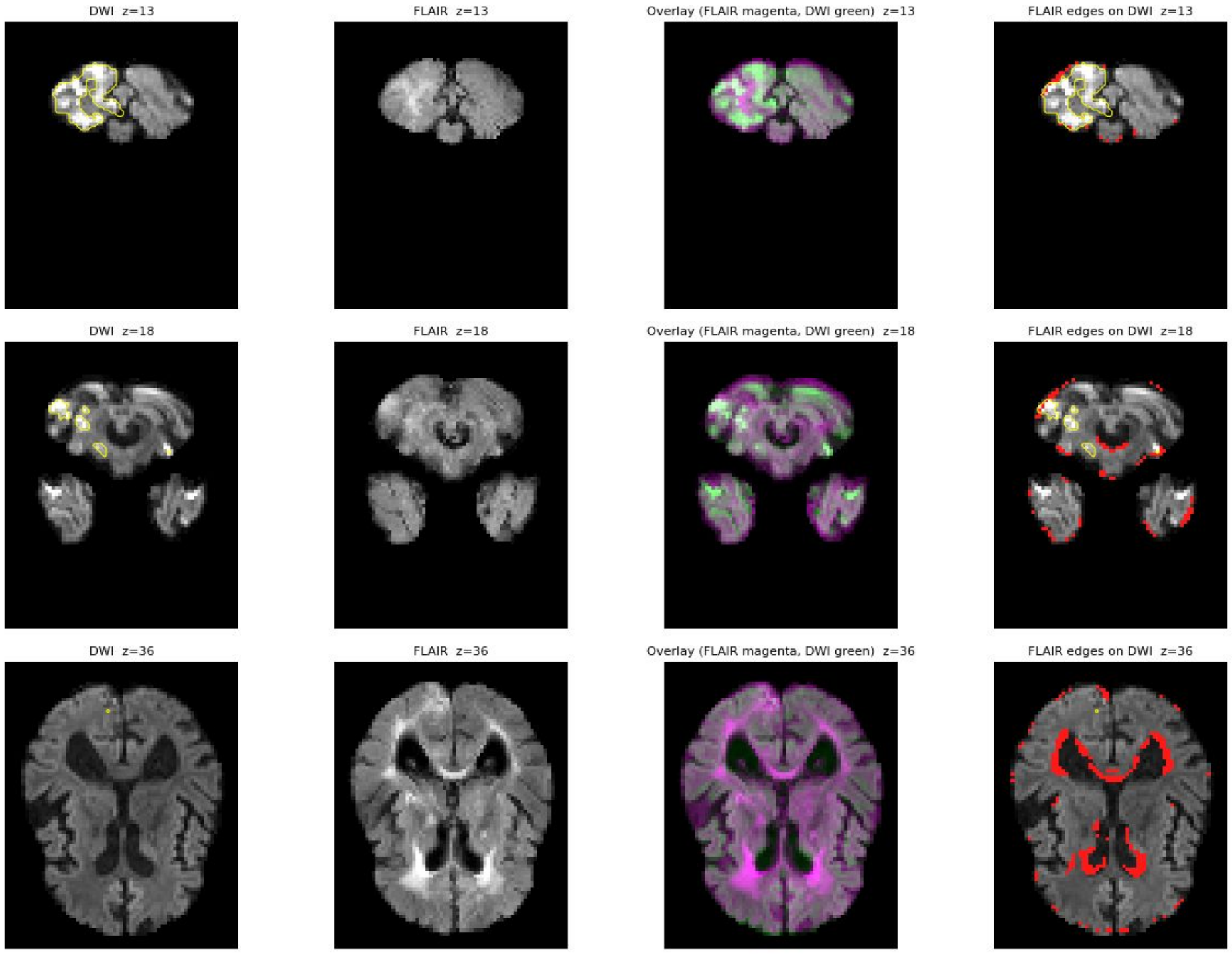

**Figure S18.** FLAIR alignment check for sub-strokecase0224 (development set, subset A), kept at header-based alignment. Rows show three axial slice levels. Columns show DWI with the expert lesion outline (yellow), resampled FLAIR, an overlay (FLAIR magenta, DWI green) and FLAIR edges (red) on DWI.

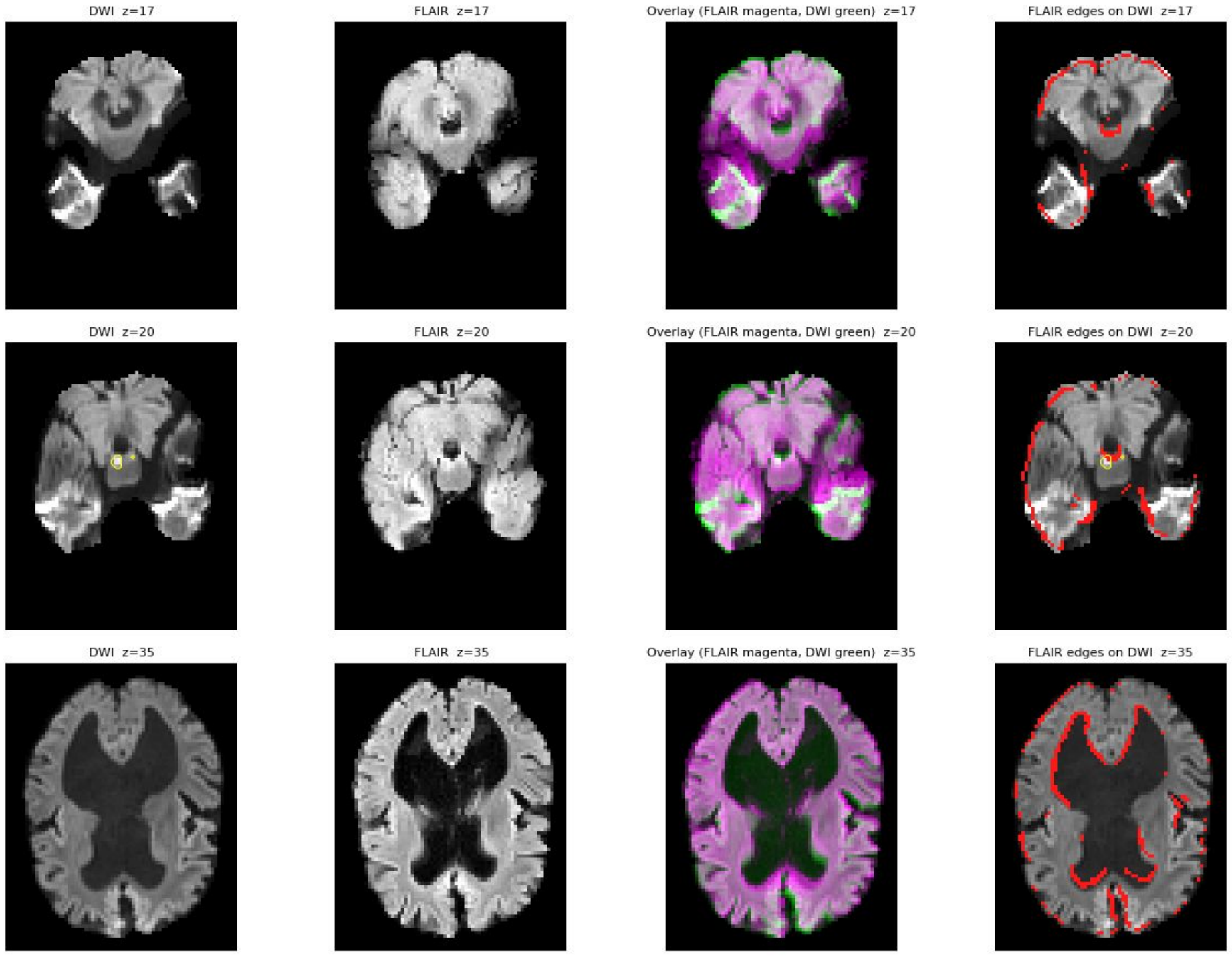

**Figure S19.** FLAIR alignment check for sub-strokecase0234 (development set, subset A), kept at header-based alignment. Rows show three axial slice levels. Columns show DWI with the expert lesion outline (yellow), resampled FLAIR, an overlay (FLAIR magenta, DWI green) and FLAIR edges (red) on DWI.

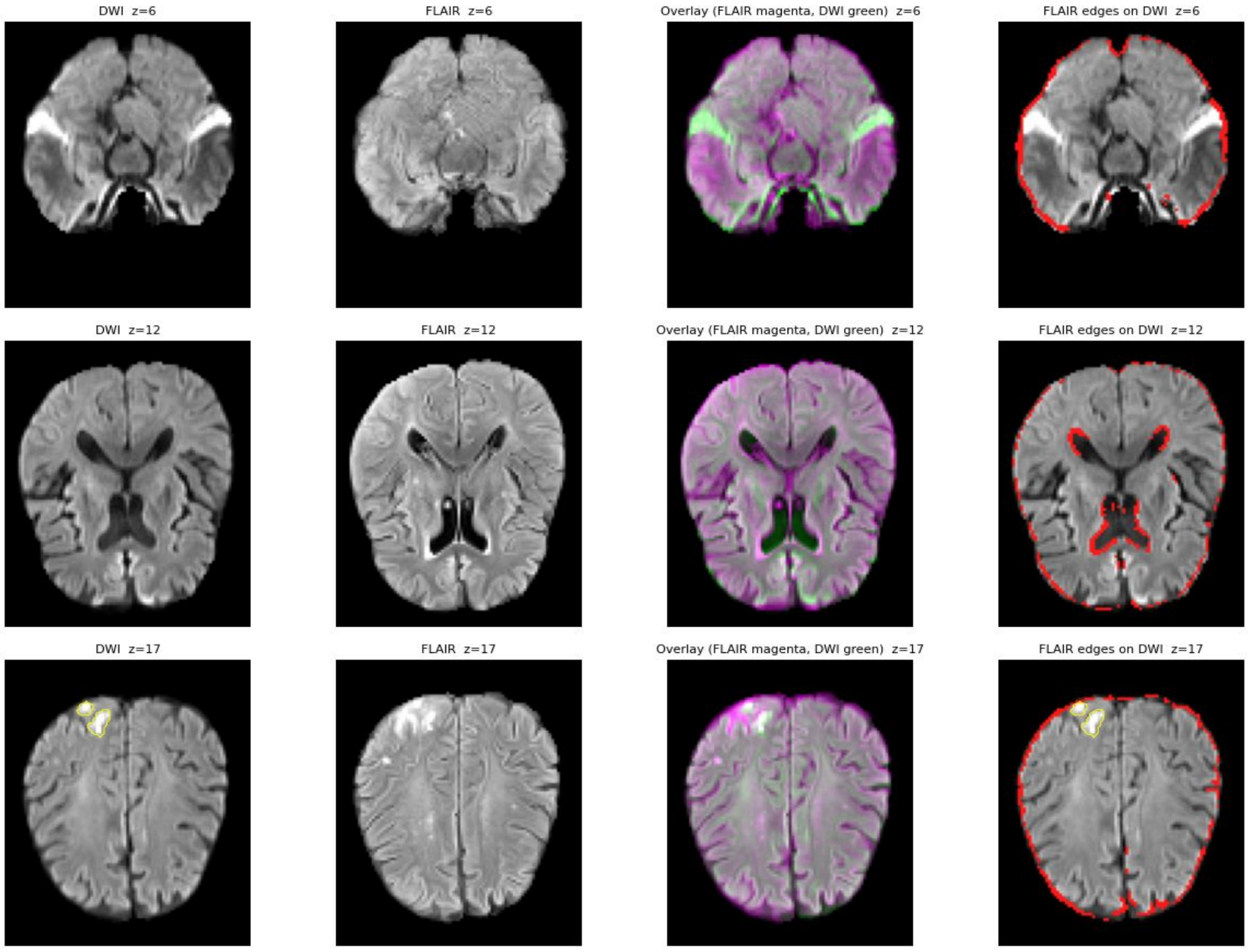

**Figure S20.** FLAIR alignment check for sub-strokecase0241 (development set, subset B), kept at header-based alignment. Rows show three axial slice levels. Columns show DWI with the expert lesion outline (yellow), resampled FLAIR, an overlay (FLAIR magenta, DWI green) and FLAIR edges (red) on DWI.

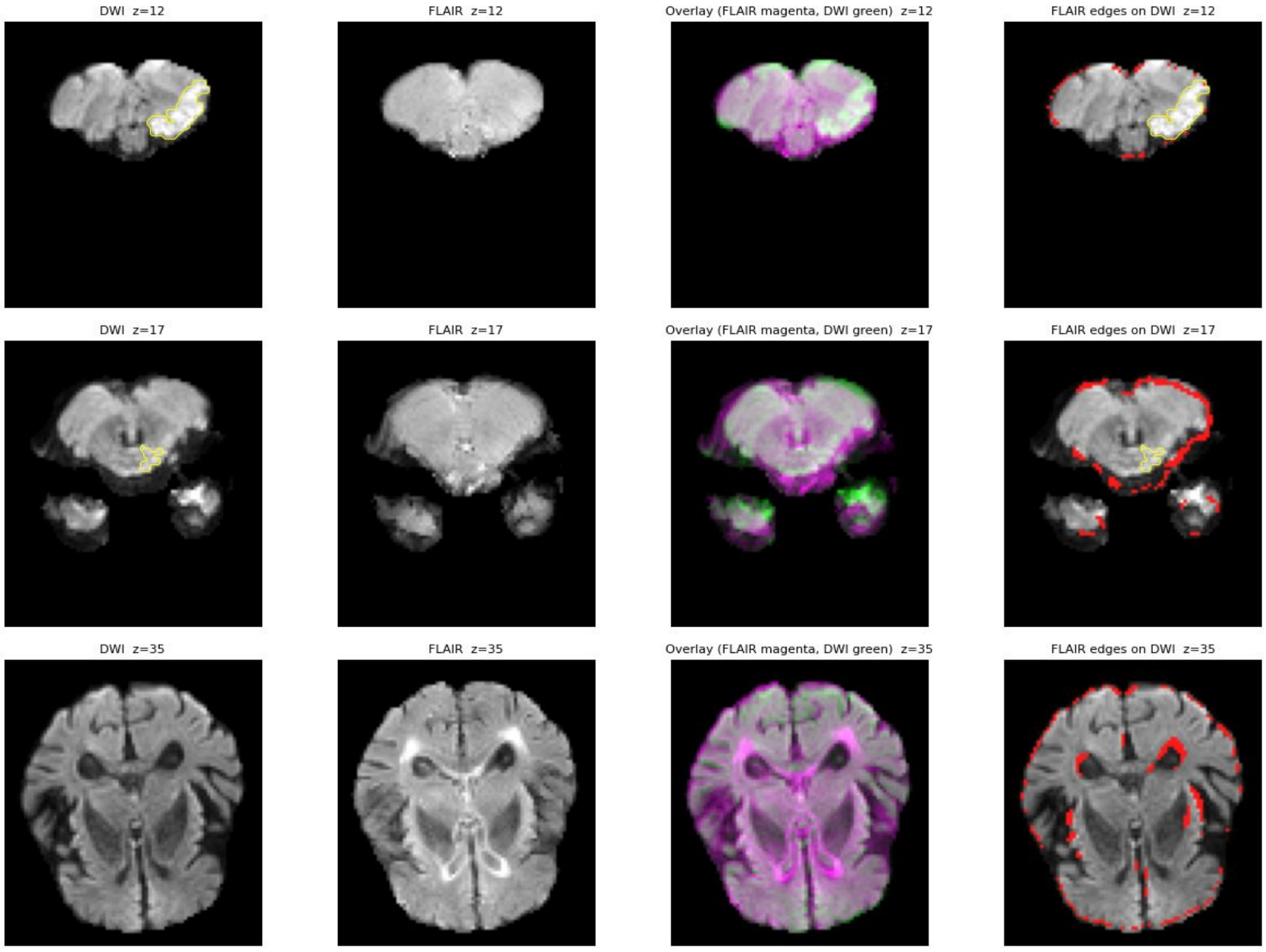

**Figure S21.** FLAIR alignment check for sub-strokecase0242 (test set, subset A), kept at header-based alignment. Rows show three axial slice levels. Columns show DWI with the expert lesion outline (yellow), resampled FLAIR, an overlay (FLAIR magenta, DWI green) and FLAIR edges (red) on DWI.

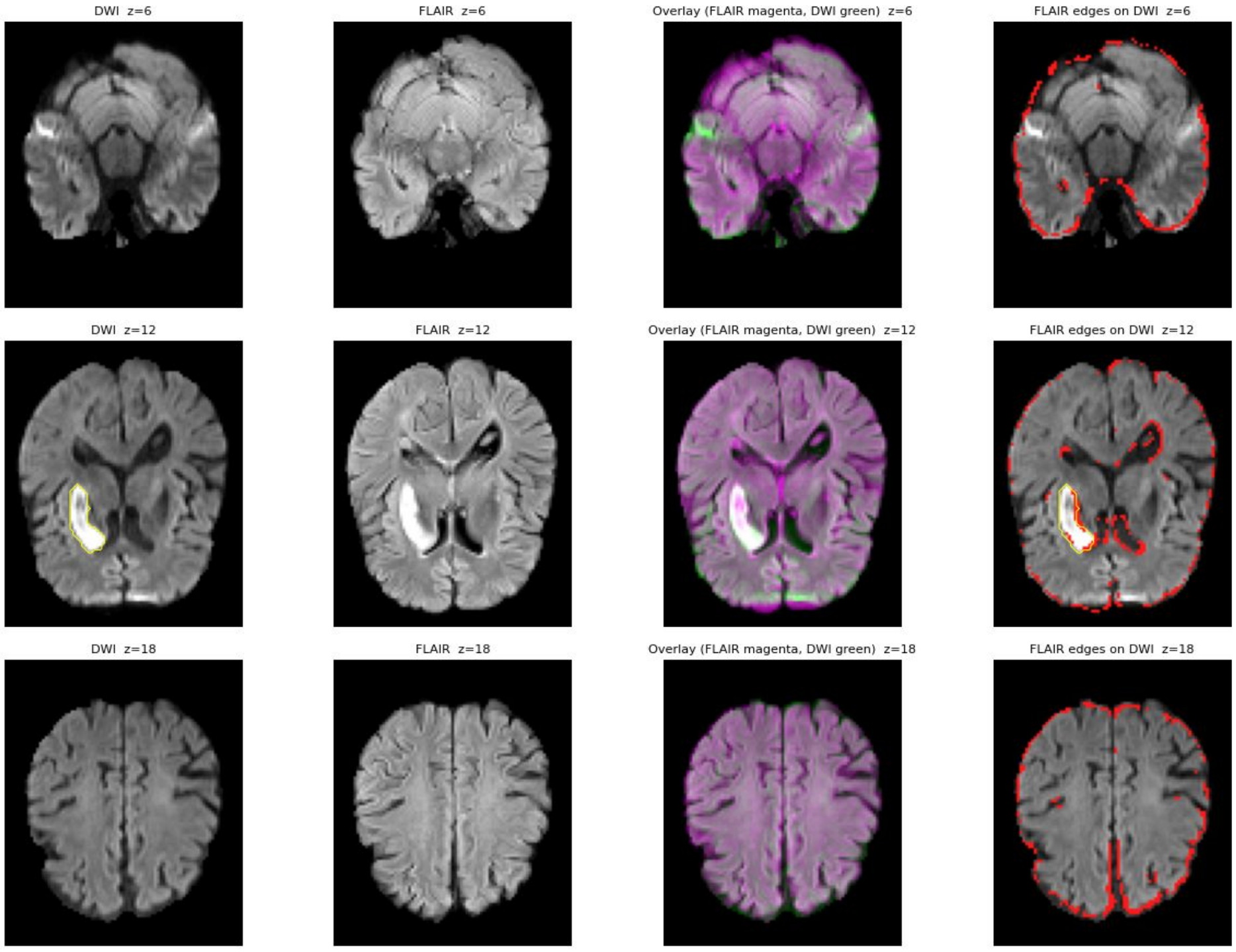

**Figure S22.** FLAIR alignment check for sub-strokecase0249 (development set, subset B), kept at header-based alignment. Rows show three axial slice levels. Columns show DWI with the expert lesion outline (yellow), resampled FLAIR, an overlay (FLAIR magenta, DWI green) and FLAIR edges (red) on DWI.